\documentclass[11pt,a4paper]{article}
\usepackage[T1]{fontenc}
\usepackage{lmodern}
\usepackage[margin=1in]{geometry}
\usepackage{amsmath,amssymb,amsthm,mathtools}
\usepackage{array,booktabs,float,enumitem}
\usepackage[noend]{algpseudocode}

\usepackage{xcolor,microtype,tikz,tcolorbox,capt-of}
\usepackage[colorlinks=true,allcolors={blue},pdfusetitle]{hyperref}
\floatstyle{ruled}
\newfloat{algorithm}{tbp}{loa}
\floatname{algorithm}{Algorithm}
\newtheorem{theorem}{Theorem}[section]
\newtheorem{lemma}[theorem]{Lemma}
\newtheorem{definition}[theorem]{Definition}
\newtheorem{proposition}[theorem]{Proposition}
\theoremstyle{definition}

\numberwithin{equation}{section}
\newcommand{\E}{\mathbb E}
\newcommand{\bX}{\mathbf X}
\newcommand{\bP}{\mathbf P}
\newcommand{\ind}{\mathbf{1}}
\newcommand{\Risk}{\mathcal R}

\newcommand{\eps}{\varepsilon}
\DeclarePairedDelimiter\floor{\lfloor}{\rfloor}
\DeclarePairedDelimiter\ceil{\lceil}{\rceil}
\setlist{itemsep=2pt,topsep=5pt}
\setlist[itemize]{label=$\bullet$}
\title{Optimal Picking Sequences for Chores}

\author{Zehan Lin \and Ankang Sun \and Xiaowei Wu}

\date{\today}

\begin{document}

\pagestyle{plain}
\maketitle
\thispagestyle{empty}

\begin{abstract}
We study the allocation of indivisible chores among $n$ agents with additive costs when only their rankings of the chores are known. 
In prior work, Aziz, Li, and Wu (MAPR 2024) proposed the sesqui-round robin picking sequence and showed that it yields optimal maximin share (MMS) approximations for two or three agents, and a $1.67$-MMS allocation for general $n$. 
Subsequently, Feige and Huang (EC 2023) improved this ratio to $1.6$. In this work, for every $n$, we present an algorithm that computes the optimal MMS approximation ratio $\alpha_n$ achievable by deterministic ordinal algorithms and constructs a picking sequence attaining it. We illustrate this method for fixed $n$ and show that $\alpha_n$ converges to a constant $\beta \approx 1.527$.
\end{abstract}

{
\small
\renewcommand{\contentsname}{Contents}
\setcounter{tocdepth}{2}
\tableofcontents
}
\newpage

\section{Introduction}\label{sec:introduction}

We study the fair allocation of $m$ indivisible chores $M=\{e_1,\ldots,e_m\}$ among $n$ agents $N$ with nonnegative additive costs.
A standard fairness benchmark is the \emph{maximin share} (MMS), introduced by Budish~\cite{Bud11}.
For chores, an agent's MMS is the smallest cost she can guarantee by partitioning the chores into $n$ bundles and receiving the most costly bundle.
MMS allocations do not always exist, even for three agents~\cite{ARSW17}.
We seek the smallest $\alpha$ for which each agent can be guaranteed a bundle costing at most $\alpha$ times her MMS.

In this work, we consider \emph{ordinal preferences}~\cite{BL16,ALW24}, where we only know the ordering of the chores for each agent, but not the numerical costs.
Consequently, an agent may know which task requires the most effort without knowing whether it is harder than the next two tasks combined.
The goal is to compute an allocation of the chores such that for any cardinal cost functions consistent with the ordering, the allocation offers a small MMS approximation.
It can be shown that it is without loss of generality (w.l.o.g.) to consider \emph{identical-ordering} (IDO) instances, where all agents agree on the same ordering of the chores.
Suppose this ordering is $e_1,e_2,\ldots,e_m$, where $e_1$ is the most costly to all agents and $e_m$ is the least costly.
An allocation then corresponds to a length-$m$ vector $(a_1,a_2,\ldots,a_m)$, where $a_i\in N$ indicates the agent receiving chore $e_i$; we call this an \emph{allocation sequence}.
Equivalently, this corresponds to a \emph{picking sequence}, where agents take turns choosing a least costly remaining chore in the reverse order $(a_m,a_{m-1},\ldots,a_1)$.
Our goal is to design an allocation sequence achieving a small approximation ratio.
For example, since agent $a_1$ receives the most costly chore $e_1$, she should receive fewer chores among $\{e_2,\ldots,e_m\}$ to keep the overall ratio small.

In the prior literature, Aziz, Li, and Wu~\cite{ALW24} gave a $5/3$-MMS allocation sequence for every $n$.
Their sequence (which they call \emph{sesqui-round robin}) repeats the \emph{pattern} $1,2,\ldots,n,n,\ldots,\lfloor n/2\rfloor+1$.
For example, for $n=2$ agents, the allocation sequence is $122122\ldots$; for $n=3$ agents, the sequence is $1233212332\ldots$.
These sequences are optimal for two and three agents, with ratios $4/3$ and $7/5$, respectively.
For four agents, they observed that their sequence is no longer optimal and asked for the optimal ratio for $n\ge4$.
The same question arises in ordinal scheduling, where jobs are assigned to identical machines given only the order of their processing times.
Liu, Sidney, and van Vliet~\cite{LSV96} proved the optimal ratios for two and three machines and bounds of $23/16$ and $101/70$ for four machines.
Epstein~\cite{Eps23} strengthened the lower bounds for small numbers of machines.
For general $n$, Feige and Huang~\cite{FH23} improved the guarantee from $5/3\approx 1.67$ to $1.6$-MMS, and reported computer-assisted results suggesting a ratio below $1.543$ for large $n$.
It has remained open whether an optimal picking sequence exists for $n\ge 4$, and what MMS approximation ratio it guarantees.

\subsection{Our Results}

In this work, we resolve this question by providing an algorithm that computes an optimal picking sequence for every $n$.
We denote by $\alpha_n$ the infimum, over all deterministic ordinal algorithms, of the worst-case MMS approximation ratio for $n$ agents and any number of chores.

\begin{tcolorbox}[colback=black!4,colframe=black!4,boxrule=0pt,arc=0pt,left=8pt,right=8pt,top=7pt,bottom=7pt]
\textbf{Main result (Theorem~\ref{thm:finite}).}
\emph{For every $n$, we can compute $\alpha_n$ exactly and construct an optimal sequence consisting of a finite prefix followed by a repeating pattern.}
\end{tcolorbox}

For every $n$, we show that the optimal sequence can be computed in time $f(n)+O(m)$, where $f$ is a computable function.
In other words, for fixed $n$, the algorithm runs in $O(m)$ time.

\paragraph{Ratio and pattern for fixed $n$.}
We compute the optimal sequences and corresponding ratios $\alpha_n$ for $n\in \{2,3,\ldots,10\}$ (see Table~\ref{tab:values} and Figure~\ref{fig:values}).
Interestingly, all of these sequences simply repeat a pattern starting from the first position; we report the pattern length $q$ in the third column of Table~\ref{tab:values}.
Notably, for four agents, the optimal ratio $\alpha_4 = 49/34$ closes the gap between $23/16$ and $101/70$ of~\cite{LSV96} and answers the open question of~\cite{ALW24}.
We also observe that $\alpha_9>\alpha_{10}$, which refutes the monotonicity conjecture of~\cite{ALW24}.

\paragraph{The limiting ratio.}
We also characterize the limiting ratio $\beta = \lim\limits_{n\to\infty} \alpha_n$.
Feige and Huang~\cite{FH23} proved an asymptotic lower bound of approximately $1.52408$ for allocation sequences whose first $2n$ entries are $1,2,\ldots,n,n,\ldots,1$.
We allow arbitrary orders and show that $\beta\approx 1.527$ is the solution of a continuous optimization problem.
By restricting ranks and costs to a finite grid and solving linear programs, we can approximate $\beta$ to within any rational $\eps\in(0,1]$ in time polynomial in $1/\eps$ and the encoding length of $\eps$.
Moreover, we show that $\beta-O(1/n) \le \alpha_n \le \beta+O(\log n /n)$ for all $n$.

\begin{center}
\begin{minipage}[htb]{.37\linewidth}
\centering
\small
\renewcommand{\arraystretch}{1.13}
\begin{tabular*}{\linewidth}{@{\extracolsep{\fill}}crr@{}}
\toprule
$n$ & $\alpha_n$ & $q$\\
\midrule
2 & $4/3\approx 1.333$ & $3$ \\
3 & $7/5= 1.4$ & $5$ \\
4 & $49/34\approx 1.441$ & $34$ \\
5 & $73/50=1.46$ & $100$ \\
6 & $757/516\approx 1.467$ & $129$ \\
7 & $173/117\approx 1.479$ & $126$ \\
8 & $40/27\approx 1.481$ & $125$ \\
9 & $3/2=1.5$ & $49$ \\
10 & $407/273\approx 1.491$ & $443$ \\
\bottomrule
\end{tabular*}
\captionof{table}{Ratios and pattern lengths.}\label{tab:values}
\end{minipage}\hfill
\begin{minipage}[htbp]{.6\linewidth}
\centering
\small
\begin{tikzpicture}[x=0.858cm,y=18.9cm,font=\small]
\definecolor{series}{HTML}{105B73}
\definecolor{gridlines}{HTML}{CBD2D7}
\foreach \y/\txt in {0.03/1.35,0.08/1.40,0.13/1.45,0.18/1.50}{
  \draw[gridlines] (-0.14,\y) -- (8.2,\y);
  \node[anchor=east] at (-0.12,\y) {$\txt$};
}
\draw[black!50] (-0.14,0) -- (8.2,0);
\foreach \x in {0,1,...,8}{
 \pgfmathtruncatemacro{\agents}{\x+2}
 \node[anchor=north] at (\x,-0.001) {$\agents$};
}
\node[anchor=north] at (4,-0.026) {Number of agents $n$};
\draw[black!65,dashed,line width=.7pt] (-0.14,0.206658) -- (8.2,0.206658);
\node[anchor=east] at (-0.12,0.206658) {$\beta$};
\draw[series,line width=1.1pt,line join=round] plot coordinates {(0,0.013333333) (1,0.080000000) (2,0.121176471) (3,0.140000000) (4,0.147054264) (5,0.158632479) (6,0.161481481) (7,0.180000000) (8,0.170842491)
};
\fill[series] (0,0.013333333) circle (2.25pt);
\fill[series] (1,0.080000000) circle (2.25pt);
\fill[series] (2,0.121176471) circle (2.25pt);
\fill[series] (3,0.140000000) circle (2.25pt);
\fill[series] (4,0.147054264) circle (2.25pt);
\fill[series] (5,0.158632479) circle (2.25pt);
\fill[series] (6,0.161481481) circle (2.25pt);
\fill[series] (7,0.180000000) circle (2.25pt);
\fill[series] (8,0.170842491) circle (2.25pt);
\end{tikzpicture}

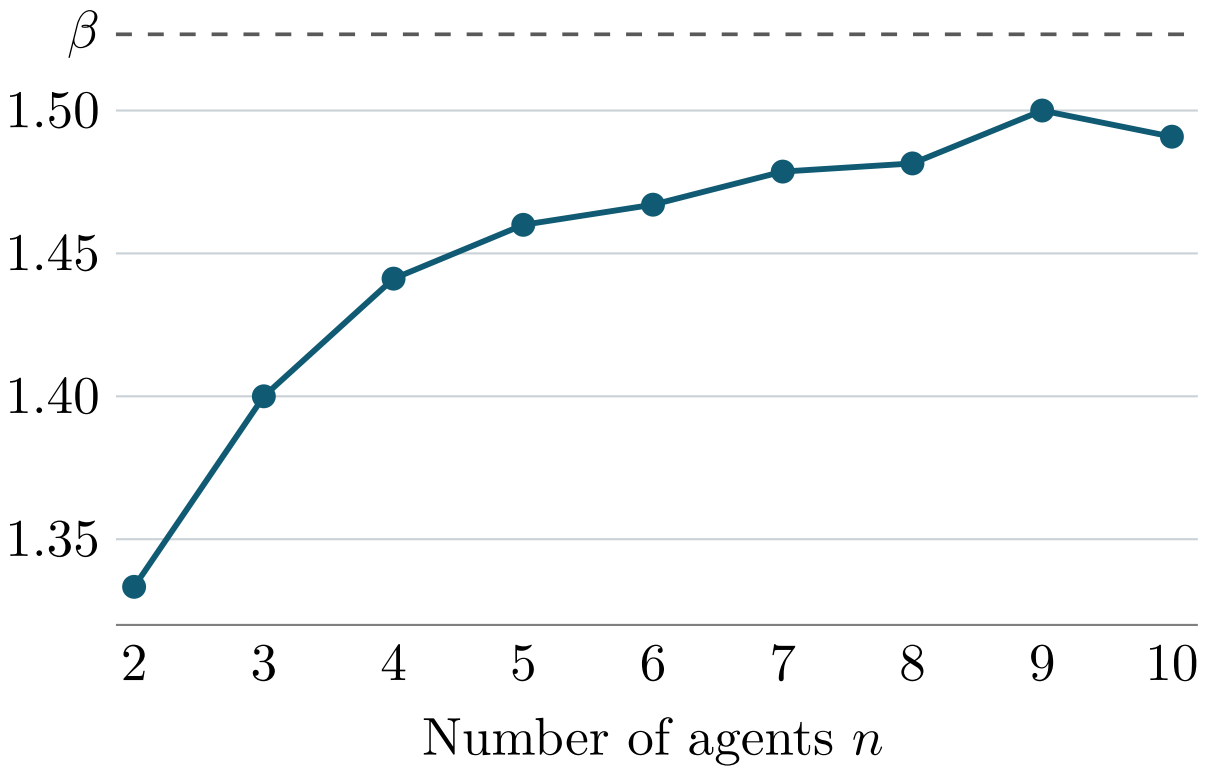
\captionof{figure}{Optimal ratios $\alpha_n$ and their limit $\beta$.}\label{fig:values}
\end{minipage}
\end{center}

\subsection{A Technical Overview}

Fix the number $n$ of agents.
In principle, when the number $m$ of chores is also fixed, we can enumerate all picking sequences of length $m$ and evaluate each sequence's approximation ratio by finding the worst-case cost function.
Picking the best sequence certifies the optimal ratio $\alpha_{n,m}$ for instances with $n$ agents and $m$ chores.
Because we can always append a dummy chore of cost~$0$ without changing any agent's MMS, the optimal ratio never decreases as $m$ grows:
\begin{equation*}
 \alpha_{n,1} \le \alpha_{n,2} \le \cdots
 \qquad\text{and}\qquad
 \alpha_n = \sup_{m \ge 1}\{\alpha_{n,m}\} = \lim_{m \to \infty}\alpha_{n,m}.
\end{equation*}

The key question is: \emph{can we turn this conceptual search into a finite algorithm?}
We answer this in two steps.
First, for any fixed allocation sequence of length $m$, we show that the worst-case cost function (and hence the exact approximation ratio of the sequence) can be computed by solving a linear program.
Second, and most importantly, we prove that there must exist a finite $m$ (depending only on $n$) at which an optimal sequence of length $m$ can be extended indefinitely by repeating a finite pattern without increasing its ratio $\alpha_{n,m}$.
As soon as our search finds such an extendable sequence, we can stop, certify $\alpha_n = \alpha_{n,m}$, and get $\alpha_n$ from the LP.

\paragraph{Extending a finite prefix via rate limits.}
To determine whether a finite prefix can be extended forever without exceeding ratio $r$, imagine appending many chores of the same small cost after the prefix.
We examine the largest fraction of these tail chores agent~$i$ can absorb without pushing her worst-case load above $r$ times her MMS.
We call this upper bound her \emph{rate limit} $x_i$.
Consider the optimal $4$-chore prefix $(1, 2, 2, 1)$ for $n = 2$ agents at ratio $r = 4/3$:
\begin{itemize}
  \item \textbf{Agent~$1$ ($x_1 = 1/3$):} Agent~$1$ receives the single heaviest chore. Suppose this chore accounts for half of the total cost (already one full MMS) and the other half is spread evenly over many tiny tail chores. To stay within $4/3$, agent~$1$ can take at most $1/3$ of the tail chores, giving $x_1 = 1/3$.
  \item \textbf{Agent~$2$ ($x_2 = 2/3$):} If all chores have the same small cost, agent~$2$'s MMS is half the total cost, so staying within $4/3$ allows her to take at most $(4/3) \times (1/2) = 2/3$ of all chores in the long run, giving $x_2 = 2/3$.
\end{itemize}
Because $x_1 + x_2 = 1/3 + 2/3 = 1$, the two agents can absorb the entire stream of future chores.
Their rate limits determine how often each agent should appear in the repeating pattern (one pick for agent~$1$ per two picks for agent~$2$).
The order inside the pattern also matters, since the chore stream may stop partway through a cycle: because agent~$1$ just received the fourth chore, we give the next two chores to agent~$2$ and repeat $(2, 2, 1)$.
As Figure~\ref{fig:rate-overview} shows, this recovers the sesqui-round-robin sequence of Aziz, Li, and Wu~\cite{ALW24}.
For $n = 4$ agents, the same rate-limit framework improves their ratio from $3/2 = 1.5$ to the exact optimum $\alpha_4 = 49/34 \approx 1.441$.

\begin{center}
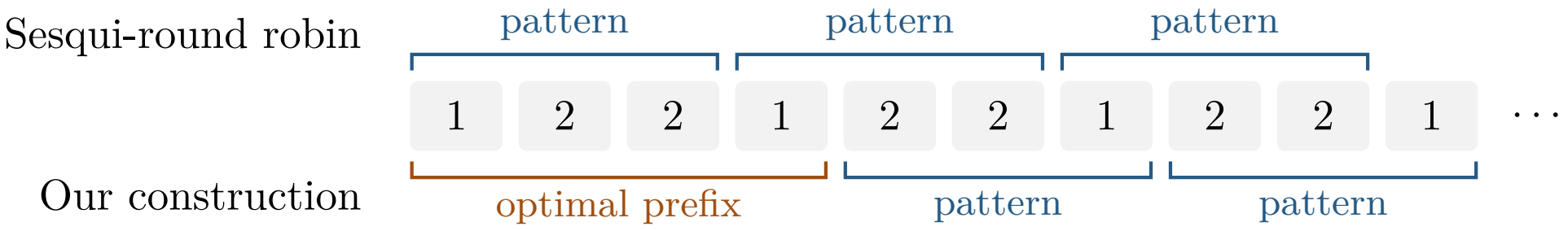

\begin{tikzpicture}[x=.88cm,y=1cm,font=\small]
  \definecolor{patternink}{HTML}{245A85}
  \definecolor{prefixink}{HTML}{A04E0E}
  \tikzset{pattern mark/.style={draw=patternink,line width=.8pt},
           prefix mark/.style={draw=prefixink,line width=.8pt}}
  \foreach \k/\i in {1/1,2/2,3/2,4/1,5/2,6/2,7/1,8/2,9/2,10/1}
    \node[fill=black!5,rounded corners=2pt,minimum width=.75cm,
          minimum height=.57cm,inner sep=0pt] at (\k,0) {$\i$};
  \node at (11,0) {$\cdots$};
  \node[anchor=east] at (.28,.64) {Sesqui-round robin};
  \node[anchor=east] at (.28,-.64) {Our construction};
  \foreach \s in {1,4,7}{
    \draw[pattern mark] (\s-.41,.37) -- ++(0,.13) -- ++(2.82,0) -- ++(0,-.13);
    \node[text=patternink,font=\footnotesize] at (\s+1,.74) {pattern};
  }
  \draw[prefix mark] (.59,-.37) -- ++(0,-.13) -- ++(3.82,0) -- ++(0,.13);
  \node[text=prefixink,font=\footnotesize] at (2.5,-.74) {optimal prefix};
  \foreach \s in {5,8}{
    \draw[pattern mark] (\s-.41,-.37) -- ++(0,-.13) -- ++(2.82,0) -- ++(0,.13);
    \node[text=patternink,font=\footnotesize] at (\s+1,-.74) {pattern};
  }
\end{tikzpicture}
\captionof{figure}{Two descriptions of the same optimal allocation sequence for two agents.}
\label{fig:rate-overview}
\end{center}

\paragraph{The limiting ratio: why varying $x_i$ improves $5/3$ to $\beta \approx 1.527$.}
What happens when $n$ is large?
To beat ratio $2$, no agent can take two of the first $n$ chores, so label the agents $1, 2, \ldots, n$ in the order they receive their first chore.
Against $i$ chores of cost~$1$ plus $n - i$ in tiny tail chores, agent~$i$ incurs load $1 + (n - i) x_i$, so staying below ratio $r$ caps her rate at
\begin{equation*}
  1 + (n - i)\, x_i \le r
  \qquad \Longrightarrow \qquad
  n x_i \le \frac{r - 1}{1 - i/n}.
\end{equation*}
Thus, agent~$1$ must keep $n x_1 \le r - 1$, whereas later agents can carry much larger rates (up to $n x_i \le r$ when all chores are tiny).
Aziz, Li, and Wu~\cite{ALW24} exploit this asymmetry with \emph{two} flat tiers: $n x_i = 2/3$ for the first $n/2$ agents and $4/3$ for the rest.
This improves round robin's ratio of $2$ to $5/3$ (tight at $i = 1$ and $i = n/2 + 1$), though flat tiers waste slack before $n/2$.
Feige and Huang~\cite{FH23} move beyond two tiers by combining opposite-order first two rounds with non-uniform rates, achieving $1.6$-MMS analytically (and roughly $1.543$ numerically) while showing that opposite rounds cannot beat $\approx 1.524$.
We close the remaining gap by optimizing early picks and smoothly varying rates $x_i$ jointly (Figure~\ref{fig:rate-profile-overview}): $n x_i$ starts at $\beta - 1 \approx 0.527$ near $i = 1$, climbs along $\frac{\beta - 1}{1 - i/n}$ to $\beta \approx 1.527$ around $0.66 n$, and tapers along $\frac{2(\beta - 1)}{i/n}$ toward $\approx 1.053$ near $i = n$ (where agents take their second chore early in round~2).
This preserves $\sum_{i=1}^n x_i = 1$ while driving the worst-case ratio to $\beta \approx 1.527$.

\begin{center}
\begin{tikzpicture}[x=8.0cm,y=2.1cm,font=\small]
  \definecolor{optink}{HTML}{245A85}
  \definecolor{alwink}{HTML}{A04E0E}

  % Subtle shaded area under the smooth rate curve (area = 1)
  \fill[optink!8]
    (0,0) -- plot[domain=0:0.6561,samples=40] (\x,{0.52408/(1-\x)})
    -- (0.6877,1.5241)
    -- plot[domain=0.6877:1.0,samples=25] (\x,{1.04816/\x})
    -- (1.0,0) -- cycle;

  % Subtle reference guides
  \draw[black!15,thin] (0,1.0) -- (1.0,1.0);
  \draw[black!20,dotted] (0.5,0) -- (0.5,1.3333);
  \draw[optink!40,dotted] (0,1.5241) -- (0.6561,1.5241);

  % Axes
  \draw[->,black!80] (0,0) -- (1.07,0) node[right,font=\small] {agent index $i$};
  \draw[->,black!80] (0,0) -- (0,1.74) node[above,font=\small] {rescaled rate $n x_i$};

  % ALW24 two-tier step function: 2/3 on [0, n/2], 4/3 on (n/2, n]
  \draw[alwink,line width=1.2pt,dashed]
    (0,0.6667) -- (0.5,0.6667) -- (0.5,1.3333) -- (1.0,1.3333);

  % Smooth varying rate profile (exact area = 1)
  \draw[optink,line width=1.35pt,domain=0:0.6561,samples=40]
    plot (\x,{0.52408/(1-\x)});
  \draw[optink,line width=1.35pt] (0.6561,1.5241) -- (0.6877,1.5241);
  \draw[optink,line width=1.35pt,domain=0.6877:1.0,samples=25]
    plot (\x,{1.04816/\x});

  % Ticks and axis labels
  \foreach \x/\lbl in {0/{1}, 0.5/{n/2}, 1.0/{n}} {
    \draw[black!70] (\x,0) -- (\x,-0.028);
    \node[below,font=\footnotesize] at (\x,-0.03) {$\lbl$};
  }
  \foreach \y/\lbl in {0.6667/{\frac{2}{3}}, 1.0/{1}, 1.3333/{\frac{4}{3}}, 1.5241/{\approx 1.527}} {
    \draw[black!70] (0,\y) -- (-0.011,\y);
    \node[left,font=\footnotesize] at (-0.014,\y) {$\lbl$};
  }

  % Clean horizontal legend placed well clear above the curves
  \draw[alwink,line width=1.2pt,dashed] (0.02,2.04) -- (0.09,2.04);
  \node[right,font=\footnotesize,text=alwink] at (0.10,2.04)
    {Two tiers (\cite{ALW24}, ratio $5/3$)};
  \draw[optink,line width=1.35pt] (0.74,2.04) -- (0.81,2.04);
  \node[right,font=\footnotesize,text=optink] at (0.82,2.04)
    {Varying rates (ratio $\approx 1.527$)};
\end{tikzpicture}

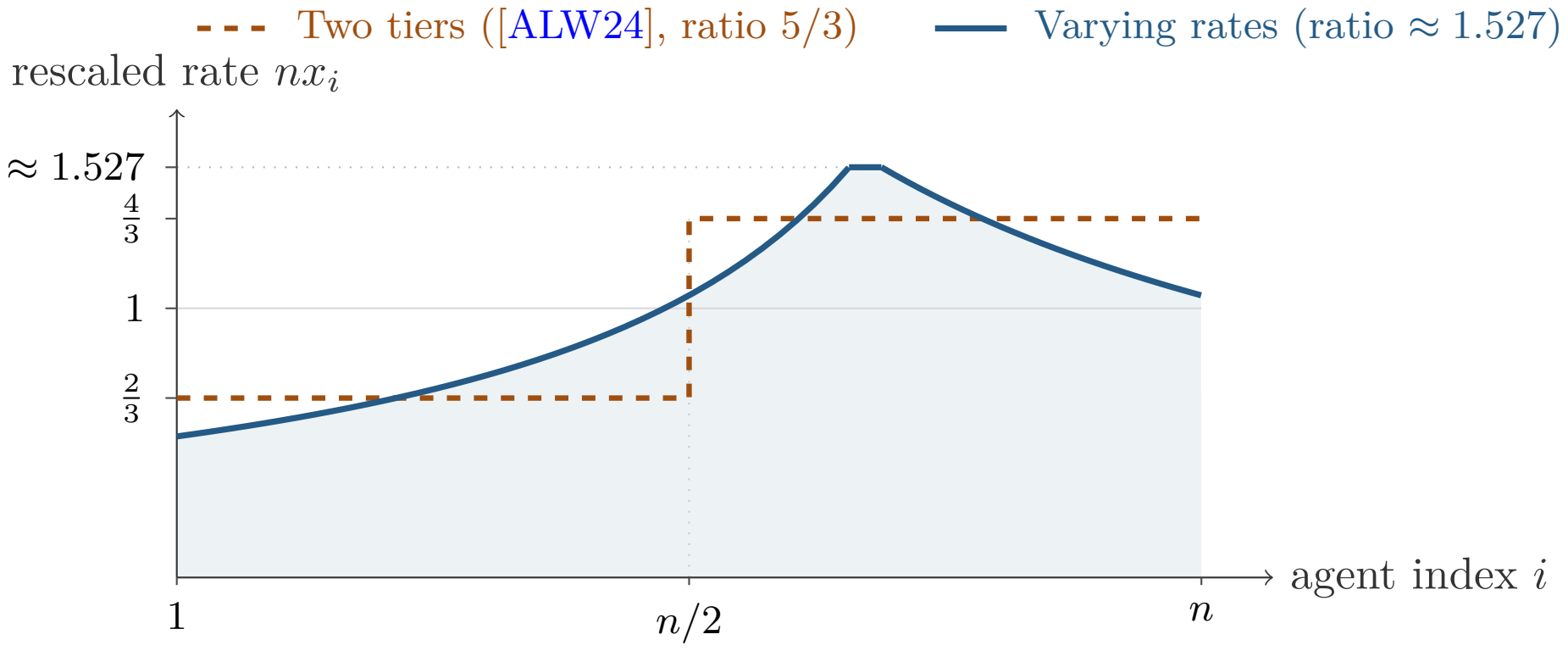
\captionof{figure}{Rescaled long-run rates $n x_i$ for large $n$.}
\label{fig:rate-profile-overview}
\end{center}

\subsection{Other Related Work}\label{subsec:related}

Due to the extensive literature on fair division, we focus on the most closely related work and refer to recent surveys for a broader overview~\cite{ALMW22,AAB23,GLD23}.

\paragraph{Cardinal Approximation of MMS.}
Aziz, Rauchecker, Schryen, and Walsh~\cite{ARSW17} initiated the study of MMS allocations for indivisible chores, proved that MMS allocations may fail to exist for $n\ge 3$, and gave a $(2-1/n)$-MMS guarantee via round robin.
Under full cardinal costs, subsequent works improved the worst-case approximation ratio to $4/3$~\cite{BK20}, $11/9$~\cite{HL21}, and $13/11$~\cite{HS23}.
On the negative side, Feige, Sapir, and Tauber~\cite{FST21} established a lower bound of $44/43$ for $n=3$, Ezra and Garbuz~\cite{EG26} proved $31/30$ for $n=4$ and $1+\Omega(1/(\log n)^2)$ for large $n$, and Feige and Grinberg~\cite{FG26} strengthened the asymptotic gap to $1+\Omega(1/\log n)$.
Recently, Lin, Liu, Tao, Wu, and Zhang~\cite{LLTWZ26} proved that under full cardinal costs, the optimal MMS approximation ratio for chores converges to $1$ as $n$ grows.

\paragraph{Other Results on MMS for Chores.}
Aziz, Li, and Wu~\cite{ALW24} also studied strategyproof mechanisms for chores under ordinal preferences.
For fixed $n$ and $\eps>0$, Lin, Liu, Tao, and Zhou~\cite{LLTZ27} obtained a $(13/11+\eps)$-MMS allocation using $O(\log m)$ bundle comparisons.
Lin, Wu, and Zhou~\cite{LWZ26} showed that every agent can receive a bundle costing at most her MMS with $o(n)$ chores unassigned.
For three agents, Wu, Xue, and Zhou~\cite{WXZ25} showed that a total subsidy of $1/6$ suffices to guarantee MMS when each chore costs at most one to each agent.
Babaioff and Feige introduced picking-order shares~\cite{BF25a} and designed picking sequences for agents with unequal responsibilities~\cite{BF25b}.
Huang and Teh~\cite{HT26} and Epstein~\cite{Eps26} studied periodic sequences in online chore allocation and ordinal scheduling, respectively.

\section{Preliminaries}\label{sec:prelim}

We study the fair allocation of a set $M=\{e_1,\ldots,e_m\}$ of $m$ indivisible chores among a set $N=[n]$ of $n\ge2$ agents, where $[k]=\{1,\ldots,k\}$ for any positive integer $k$.
We refer to any subset $S\subseteq M$ as a \emph{bundle}, where each agent $i\in N$ has a nonnegative additive cost function $c_i\colon 2^M\to\mathbb{R}_{\ge 0}$.
For a single chore $e\in M$, we write $c_i(e)$ for $c_i(\{e\})$, so $c_i(S)=\sum_{e\in S}c_i(e)$ for every bundle $S\subseteq M$.
We denote by $\Pi_n(M)$ the set of ordered partitions $\bP=(P_1,\ldots,P_n)$ of $M$ into $n$ possibly empty bundles.
An \emph{allocation} is an ordered $n$-partition $\bX=(X_1,\ldots,X_n)\in\Pi_n(M)$ that assigns bundle $X_i$ to each agent $i\in N$.

\begin{definition}[Maximin Share]\label{def:mms}
For each agent $i\in N$, her \emph{maximin share} (MMS) is
\begin{equation*}
 \mu_i=\min_{\bP\in\Pi_n(M)}\left\{\max_{j\in N}\left\{c_i(P_j)\right\}\right\}.
\end{equation*}
For $\alpha\ge 1$, an allocation $\bX$ is \emph{$\alpha$-MMS} if $c_i(X_i)\le\alpha\cdot\mu_i$ for all $i\in N$, and \emph{MMS} if $\alpha=1$.
\end{definition}

Any partition $\bP\in\Pi_n(M)$ attaining $\mu_i$ is called an \emph{MMS partition} of agent $i$.
An ordinal algorithm receives only each agent's ranking of the chores in nonincreasing order of cost, with ties broken arbitrarily, and its approximation guarantee must hold for all cost profiles consistent with the reported rankings.
We may assume without loss of generality that $m$ is arbitrarily large by adding any number of chores that cost zero to every agent and placing them last in every ranking.
This does not change the cost of any bundle nor any agent's MMS.

We first consider an instance with \emph{identical ordering} (IDO), where $c_i(e_1)\ge\cdots\ge c_i(e_m)$ for every agent $i\in N$.
In an IDO instance, we represent an allocation by a sequence $a=(a_1,\ldots,a_m)$ of length $m$, where agent $a_k\in N$ receives chore $e_k$.
For arbitrary rankings, we implement $a$ in reverse order, where each agent in turn picks a least costly remaining chore~\cite{BL16,HL21,ALW24}.

\begin{lemma}[{\cite{ALW24}}]\label{lem:picking}
For any deterministic ordinal algorithm and any $m$, a picking sequence depending only on $n$ and $m$ achieves at least the same guarantee on instances with $m$ chores.
\end{lemma}

Throughout the paper, we describe a sequence in rank order and reverse its first $m$ entries when implementing it for $m$ chores.

\subsection{Evaluating a Sequence}\label{sec:evaluate}

By Lemma~\ref{lem:picking}, it suffices to consider IDO instances.
If $\mu_i=0$, every chore has zero cost to agent $i$.
When $\mu_i>0$, we divide her costs by $\mu_i$ so that her MMS equals one.
We write $\operatorname{MMS}(c)$ for the maximin share of an agent with cost function $c$.
Let $\mathcal C$ be the set of all nonnegative additive cost functions $c$ on $M$ satisfying
\begin{equation*}
 c(e_1)\ge\cdots\ge c(e_m) \qquad\text{and}\qquad \operatorname{MMS}(c)\le 1.
\end{equation*}
After normalization, each agent $i$ has a cost function $c_i\in\mathcal C$.
For an allocation sequence $a=(a_1,\ldots,a_m)$, let $X_i=\{e_k\mid a_k=i\}$ be the bundle assigned to agent $i$.
Since the agents' cost functions can be chosen independently, the worst-case MMS approximation ratio of $a$ is
\begin{equation*}
 \max_{(c_1,\ldots,c_n)\in\mathcal C^n}
 \left\{\max_{i\in N}\left\{c_i(X_i)\right\}\right\}
 =\max_{i\in N}\left\{\max_{c\in\mathcal C}\left\{c(X_i)\right\}\right\}.
\end{equation*}

We identify each $c\in\mathcal C$ with its cost vector $(c(e_1),\ldots,c(e_m))$ and treat omitted trailing costs as zero.
A nonincreasing vector of nonnegative costs represents a function in $\mathcal C$ if and only if its entries can be packed into $n$ bins of capacity one.
We write $c(X_i)=\sum_{k:a_k=i}c(e_k)$ for the \emph{load} of agent $i$ under $c$.
This formulation also explains the connection to ordinal scheduling. If the costs $c(e_k)$ are job processing times, the agent's MMS is the optimal makespan on $n$ identical machines.
Maximizing the load over all agents and cost vectors therefore gives exactly the competitive ratio of the corresponding scheduling algorithm.

To express the load in terms of cumulative picks, we write $t_i(k)$ for the number of picks of agent $i$ through rank $k$, with $t_i(0)=0$.
We set $c(e_{m+1})=0$ and $d_k=c(e_k)-c(e_{k+1})\ge0$, and we call a positive difference $d_k$ a \emph{drop} at rank $k$.
Summation by parts gives
\begin{equation*}
 c(X_i)=\sum_{k=1}^m t_i(k)\cdot d_k,\qquad
 \sum_{k=1}^m k\cdot d_k\le n,\qquad \sum_{k=1}^m d_k\le1,
\end{equation*}
where the two inequalities follow from $c(M)\le n$ and $c(e_1)\le 1$.
Round robin satisfies $t_i(k)\le k/n+1-1/n$ for all $k\in[m]$, which implies $c(X_i)\le 2-1/n$ and hence $\alpha_n\le 2-1/n$.
In particular, every optimal sequence assigns the first $n$ chores to distinct agents, since otherwise setting those costs to one and all remaining costs to zero would give some agent a load of at least two.

By Lemma~\ref{lem:picking}, the minimum ratio among sequences of any given length is at most $\alpha_n$.
We say that an infinite picking sequence has ratio at most $r$ if every finite prefix has ratio at most $r$.
We show that such an infinite sequence always exists for $r=\alpha_n$.
In other words, we do not need to use different picking sequences for different $m$.
For every $m$, we choose an optimal allocation sequence $a^{(m)}$ of length $m$.
Each of these sequences has ratio at most $\alpha_n$.
\begin{itemize}
    \item Among infinitely many such sequences, some agent must appear at the first rank infinitely often, because there are only $n$ agents. Let this agent be $a_1$.
    \item Among the infinitely many sequences starting with $a_1$, some agent must appear at the second rank infinitely often. Let this agent be $a_2$.
    \item Repeating this argument indefinitely gives an infinite sequence $a=(a_1,a_2,\ldots)$.
\end{itemize}
By construction, every finite prefix $(a_1,\ldots,a_k)$ is a prefix of an optimal finite sequence.
Since taking a prefix cannot increase the approximation ratio, every finite prefix has ratio at most $\alpha_n$.
The resulting diagonal sequence has the property that every finite prefix extends to arbitrarily long finite optimal sequences, so every prefix has ratio at most $\alpha_n$.

\subsection{Feasible Rates}\label{sec:rates}

Fix a sequence $a$ of ratio at most $r$.
We first consider the prefix $(a_1,\ldots,a_m)$.
For this prefix, we write $M=\{e_1,\ldots,e_m\}$ and $X_i=\{e_k\mid k\in[m],\,a_k=i\}$.
As in Section~\ref{sec:evaluate}, $\mathcal C$ denotes the set of cost functions on $M$ that respect the ranking and have MMS at most one.
A cost function $c\in\mathcal C$ leaves unused capacity $T(c)=n-c(M)$ in the bins.
If we fill this capacity with many identical small chores, an agent receiving a fraction $v$ of them incurs an additional cost of $v\cdot T(c)$.
How large can this fraction be while keeping the load of agent $i$ at most $r$ for every $c\in\mathcal C$?

\begin{definition}\label{def:feasible-rate}
We denote by $x_i^{(m)}$ the \emph{rate limit} of agent $i$ at ratio $r$ on the first $m$ ranks.
It is the largest $v\ge0$ such that
\begin{equation}\label{eq:finrate}
 c(X_i)+v\cdot T(c)
 =n\cdot v+\sum_{k=1}^m\left(t_i(k)-k\cdot v\right)\cdot d_k\le r
\end{equation}
for every $c\in\mathcal C$.
A rate $v\ge0$ is \emph{feasible} for agent $i$ on this prefix at ratio $r$ if $v\le x_i^{(m)}$.
\end{definition}

Since the prefix has ratio at most $r$, we have $c(X_i)\le r$ for every $c\in\mathcal C$.
Thus, zero is feasible, and cost functions with $T(c)=0$ impose no restriction on $v$.
It follows that
\begin{equation}\label{eq:maxrate}
 x_i^{(m)}=\inf_{c\in\mathcal C:\,T(c)>0}
 \left\{\frac{r-c(X_i)}{T(c)}\right\}.
\end{equation}

On the empty prefix, the load is zero and the unused capacity is $n$, so $x_i^{(0)}=r/n$.
When we extend a prefix by one chore, we can extend any cost function on the shorter prefix by assigning zero cost to the new chore.
This leaves both $c(X_i)$ and $T(c)$ unchanged, so every bound in~\eqref{eq:maxrate} for the shorter prefix still applies.
Hence, for the same ratio $r$,
\begin{equation*}
 \frac{r}{n}=x_i^{(0)}\ge x_i^{(1)}\ge x_i^{(2)}\ge\cdots\ge x_i^{(m)}\ge0.
\end{equation*}
In fact, only the rate limit of agent $a_m$ can decrease when we append the $m$-th chore.
For any other agent $i$, removing $e_m$ leaves her load unchanged and can only increase $T(c)$.
Thus, any rate feasible for $i$ on the first $m-1$ ranks remains feasible on the first $m$ ranks, so $x_i^{(m)}=x_i^{(m-1)}$.

For a finite sequence of length $m$, we often write $x_i$ for $x_i^{(m)}$.
For an infinite sequence, we define the \emph{rate limit} of agent $i$ at ratio $r$ as
\begin{equation*}
 x_i=\lim_{m\to\infty}x_i^{(m)}=\inf_{m\ge1}\left\{x_i^{(m)}\right\}.
\end{equation*}
This limit exists by monotonicity and nonnegativity.
A rate $v\ge0$ is \emph{feasible} for $i$ on the infinite sequence if it is feasible on every finite prefix, or equivalently, if $v\le x_i$.
In either case, we call a cost vector $c\in\mathcal C$ on a prefix of length $m$ a \emph{witness} for $x_i$ if $T(c)>0$ and $c(X_i)+x_i\cdot T(c)=r$.

\begin{figure}[htbp]
\centering
\begin{tikzpicture}[font=\small,>=stealth]
\definecolor{pickblue}{HTML}{105B73}
\definecolor{rategreen}{HTML}{268354}
\definecolor{gaporange}{HTML}{B45F06}
\tikzset{
    pick/.style={pickblue,line width=1.1pt,line join=round},
    rate/.style={rategreen,dashed,line width=.9pt},
    bound/.style={black!55,densely dashed,line width=.8pt},
    gap/.style={gaporange,<->,line width=.9pt}
}

% Left panel: cumulative picks and discrepancies.
\begin{scope}[x=.445cm,y=1.08cm]
    \draw[->] (0,0)--(15.7,0) node[below right] {rank};
    \draw[->] (0,0)--(0,4.36);
    \foreach \j in {1,2,3}{
        \draw[black!40] (-.14,\j)--(.14,\j);
        \node[anchor=east] at (-.18,\j) {$\j$};
    }
    \node[below left] at (0,0) {$0$};

    \draw[rate] (0,0)--(15,3);
    \draw[bound] (0,.8)--(15,3.8);
    \draw[pick] (0,0)--(1,0)--(1,1)--(6,1)--(6,2)
        --(11,2)--(11,3)--(15,3);

    % Legend.
    \draw[pick] (.7,3.91)--(1.9,3.91);
    \node[anchor=west] at (2.05,3.91) {$t_i(k)$};
    \draw[rate] (.7,3.54)--(1.9,3.54);
    \node[anchor=west] at (2.05,3.54) {$k\cdot x_i$};
    \draw[bound] (.7,3.17)--(1.9,3.17);
    \node[anchor=west] at (2.05,3.17) {$k\cdot x_i+b_i$};

    % Discrepancy at rank k.
    \draw[black!35,densely dotted] (8,0)--(8,1.6);
    \draw[gap] (8,1.6)--(8,2);
    \node[anchor=east,text=gaporange,inner sep=1pt,
          font=\scriptsize] at (7.86,1.80) {$D_i(k)$};
    \fill[pickblue] (8,2) circle (1.6pt);
    \node[below] at (8,0) {$k$};

    % Maximum discrepancy.
    \draw[gap] (11,2.2)--(11,3);
    \node[anchor=west,text=gaporange,inner sep=2pt]
        at (11,2.6) {$b_i$};
    \fill[pickblue] (11,3) circle (1.6pt);

    \draw (15,-.035)--(15,.035);
    \node[below] at (15,0) {$p$};
\end{scope}

% Right panel: convergence of the picking frequency.
\begin{scope}[xshift=8.55cm,x=.122cm,y=4.45cm]
    \draw[->] (0,0)--(52.5,0) node[below right] {$k$};
    \draw[->] (0,0)--(0,1.06);
    \node[below left] at (0,0) {$0$};
    \draw[black!40] (-.65,1)--(.65,1);
    \node[anchor=east] at (-.65,1) {$1$};

    \draw[rate] (0,.2)--(51,.2);
    \node[anchor=east,text=rategreen] at (0,.2) {$x_i$};

    \draw[bound] plot[domain=1:50,samples=120]
        (\x,{.2+.8/\x});
    \draw[pick] plot[samples at={1,...,50}]
        (\x,{ceil(\x/5)/\x});
    \foreach \j in {1,...,50}{
        \fill[pickblue] (\j,{ceil(\j/5)/\j}) circle (.75pt);
    }

    % Legend and limit.
    \draw[pick] (12,.87)--(17,.87);
    \node[anchor=west] at (18,.87) {$t_i(k)/k$};
    \draw[bound] (12,.77)--(17,.77);
    \node[anchor=west] at (18,.77) {$x_i+b_i/k$};

    \node[text=pickblue] at (30,.51)
        {$\displaystyle\lim_{k\to\infty}\frac{t_i(k)}{k}=x_i$};
\end{scope}
\end{tikzpicture}
\caption{Illustration for an agent picking at ranks $1,6,11,\ldots$ with rate $x_i=1/5$. Here $b_i=\max_{0\le j\le p}\{D_i(j)\}$ denotes the maximum discrepancy over the prefix of length $p$.}
\label{fig:feasible-rate}
\end{figure}
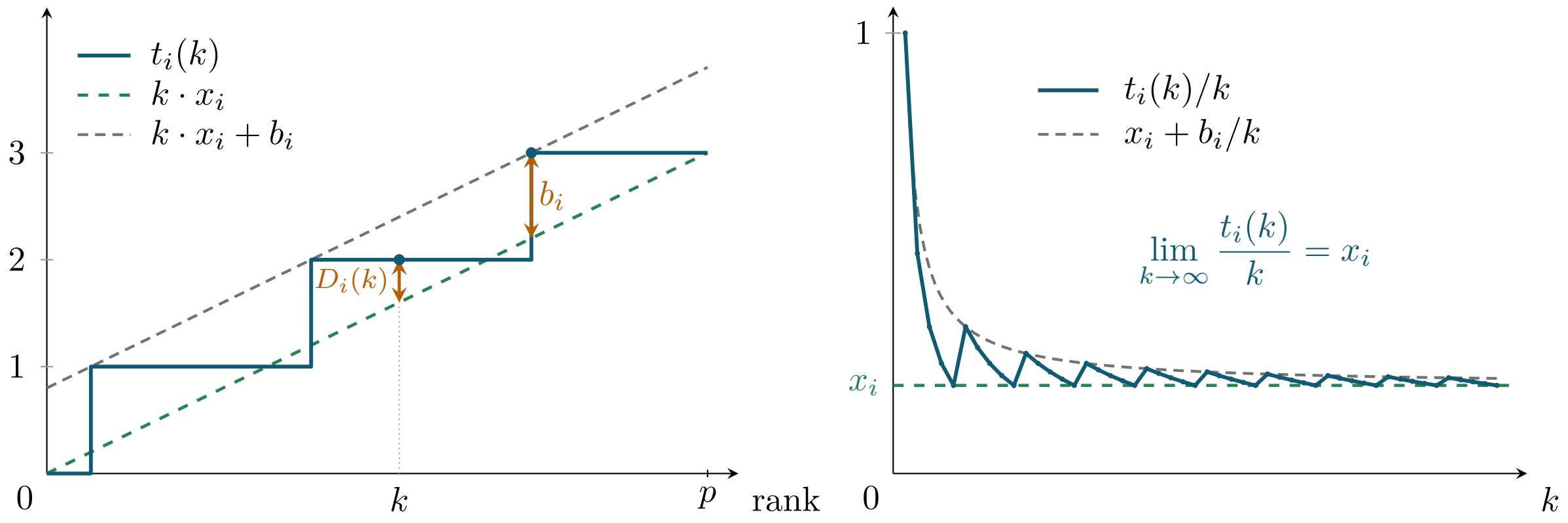

For a given sequence and rate $x_i$, we define the \emph{discrepancy} of agent $i$ at rank $k$ as $D_i(k)=t_i(k)-k\cdot x_i$.
Figure~\ref{fig:feasible-rate} illustrates the cumulative picks relative to a baseline of rate $x_i$, together with $D_i(k)$ and the maximum discrepancy over a prefix.

In the example in Figure~\ref{fig:feasible-rate}, the fraction $t_i(k)/k$ of chores received by agent $i$ converges to $x_i$.
For an arbitrary infinite sequence, we can bound the share of chores each agent receives in the long run even if this fraction does not converge.

\begin{lemma}\label{lem:freq}
If an infinite sequence has ratio at most $r$ and $x_1,\ldots,x_n$ are the rate limits at ratio $r$, then we have
\begin{equation*}
 \limsup_{k\to\infty}\left\{\frac{t_i(k)}{k}\right\}\le x_i
 \qquad \forall i\in N,
 \qquad\text{and}\qquad
 \sum_{i\in N}x_i\ge1.
\end{equation*}
In particular, there exist feasible rates at ratio $r$ summing to one.
\end{lemma}

\begin{proof}
Fix an agent $i\in N$ and a prefix of length $m$.
We first show that $\limsup_{k\to\infty} t_i(k)/k\le x_i^{(m)}$.
Take any $c\in\mathcal C$ on $M=\{e_1,\ldots,e_m\}$ with $T(c)>0$.
Let $h\le m$ be the length of $c$ after we omit trailing zeros, with $h=0$ if all costs are zero.
We pack the first $h$ chores into $n$ bins of capacity one, leaving residual capacities $s_1,\ldots,s_n$ with $\sum_{j\in N}s_j=n-c(M)=T(c)$.
For each integer $k>m$, we set $\delta=T(c)/(k-h+n)$ and append $k-h$ chores of cost $\delta$ after rank $h$.
Since
\begin{equation*}
 \sum_{j\in N}\floor*{s_j/\delta}
 \ge\sum_{j\in N}(s_j/\delta-1)
 =\frac{T(c)}{\delta}-n=k-h,
\end{equation*}
the appended chores fit into the residual space of the $n$ bins.
For all sufficiently large $k$, the cost $\delta$ does not exceed $c(e_h)$ (when $h\ge1$), so the extended vector $c'$ belongs to $\mathcal C$ for the prefix of length $k$.
Since the prefix of length $k$ has ratio at most $r$, the load of agent $i$ under $c'$ satisfies
\begin{equation*}
 c(X_i)+\bigl(t_i(k)-t_i(h)\bigr)\cdot\delta
 =c(X_i)+\frac{t_i(k)-t_i(h)}{k-h+n}\cdot T(c)\le r.
\end{equation*}
Since $h$, $n$, and $t_i(h)$ are fixed and $T(c)>0$, it follows that
\begin{equation*}
 \limsup_{k\to\infty}\left\{\frac{t_i(k)}{k}\right\}
 =\limsup_{k\to\infty}\left\{\frac{t_i(k)-t_i(h)}{k-h+n}\right\}
 \le\frac{r-c(X_i)}{T(c)}.
\end{equation*}
Taking the infimum over all such $c$ gives $\limsup_{k\to\infty} t_i(k)/k\le x_i^{(m)}$ by~\eqref{eq:maxrate}.
Letting $m\to\infty$ gives the first inequality.

Since $\sum_{i\in N}t_i(k)=k$ for every $k\ge1$, subadditivity of the upper limit gives
\begin{equation*}
 \sum_{i\in N}x_i
 \ge\sum_{i\in N}\limsup_{k\to\infty}
 \left\{\frac{t_i(k)}{k}\right\}
 \ge\limsup_{k\to\infty}\sum_{i\in N}
 \left\{\frac{t_i(k)}{k}\right\}=1.
\end{equation*}
Finally, dividing each $x_i$ by $\sum_{j\in N}x_j$ gives feasible rates summing to one, since the resulting rate for each agent $i$ is at most $x_i$.
\end{proof}

Since $x_i^{(m)}\ge x_i$ for every $i\in N$, a necessary condition for a prefix of length $m$ to admit an infinite extension at ratio $r$ is $\sum_{i\in N}x_i^{(m)}\ge1$.
If the rate limits of an infinite sequence satisfy $\sum_{i\in N}x_i=1$, then $t_i(k)/k$ converges to $x_i$ for every agent $i$.
Indeed, applying Lemma~\ref{lem:freq} to the other agents gives
\begin{equation*}
 \liminf_{k\to\infty}\left\{\frac{t_i(k)}{k}\right\}
 \ge 1-\sum_{j\ne i}\limsup_{k\to\infty}\left\{\frac{t_j(k)}{k}\right\}
 \ge 1-\sum_{j\ne i}x_j=x_i.
\end{equation*}

\section{Computing an Optimal Picking Sequence}\label{sec:fixed}

In this section, we show how to compute the ratio $\alpha_n$ and an optimal infinite picking sequence for every $n$, which establishes our first main result.

\begin{theorem}\label{thm:finite}
For every $n$, we can compute the rational ratio $\alpha_n$ and an optimal picking sequence. 
Moreover, for some integer $p \geq 1$, no sequence of length $p$ achieves a ratio below $\alpha_n$.
\end{theorem}

Several obstacles prevent a search for an optimal picking sequence.
The desired sequence must work for every number of chores $m$, so the search space consists of infinite sequences.
For a fixed finite prefix, the evaluation must still account for infinitely many continuous cost vectors, which makes direct enumeration impossible.
Moreover, a prefix that achieves the best ratio on $p$ chores may fail to stay at that ratio once more chores are added.
Even if we try lengths $p=1,2,\ldots$ in order, it is not obvious when a prefix can be extended forever at the same ratio, or whether any finite $p$ ever succeeds.

Our algorithm addresses these difficulties by searching in increasing order of the prefix length $p$ (Algorithm~\ref{alg:optimal}).
At each length $p$, it reduces the evaluation to finitely many representative cost vectors to find the minimum ratio $r$ achievable on $p$ chores.
The rate limits $x_i$ on a minimizing prefix determine whether it extends indefinitely at ratio $r$ by appending a repeating block (Lemma~\ref{lem:completion}).
Because $r \le \alpha_n$ always holds by Lemma~\ref{lem:picking}, a successful extension immediately yields $\alpha_n = r$ and stops the search.
Finally, we prove that some finite prefix always satisfies this condition (Lemmas~\ref{lem:stabilize} and~\ref{lem:witness-max}) and bound the running time of the resulting algorithm (Theorem~\ref{thm:fixedtime}).

\subsection{Extension from a Finite Prefix}\label{sec:extensiontest}
We begin with a sufficient condition for extending a finite prefix without increasing its ratio.
For a prefix of length $p$ and feasible rates $x_i$, we recall the discrepancies $D_i(k)=t_i(k)-k\cdot x_i$ from Section~\ref{sec:rates} and define the prefix discrepancy bounds
\begin{equation*}
 b_i=\max_{0\le j\le p}\left\{D_i(j)\right\}.
\end{equation*}
Intuitively, we want to extend the sequence while keeping every later discrepancy at most $b_i$.
The following condition ensures that we have enough picks at every rank $k>p$.
\begin{equation}\label{eq:fincover}
 \sum_{i\in N}\floor*{k\cdot x_i+b_i}\ge k.
\end{equation}

We begin by introducing a simple observation for moving a drop to an earlier rank with discrepancy at least as large, which will be used repeatedly in our proofs.

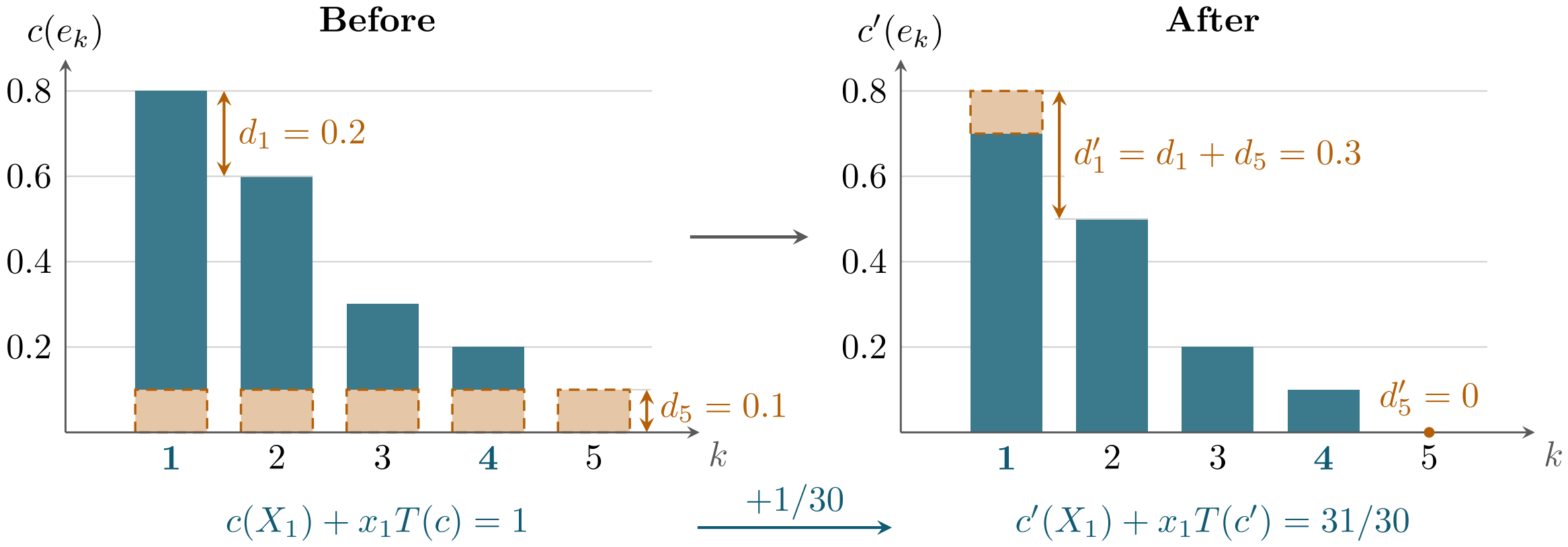
\begin{figure}[htbp]
\centering
\begin{tikzpicture}[font=\small,>=stealth,x=1.04cm,y=.42cm]
  \definecolor{pickblue}{HTML}{105B73}
  \definecolor{gaporange}{HTML}{B45F06}
  \tikzset{
    axis/.style={black!65,line width=.55pt,->},
    guide/.style={black!18,line width=.4pt},
    gap/.style={gaporange,<->,line width=.8pt},
    tag/.style={right,text=gaporange,inner sep=2pt},
    layer/.style={draw=gaporange,fill=gaporange!35,densely dashed,line width=.65pt}}
  % Heights are in tenths. The blue part of each bar has the same height in both panels.
  \foreach \offset/\panel/\cost in {0/Before/c,8.22/After/{c'}}{
    \begin{scope}[xshift=\offset cm]
      \node at (2.95,9.69) {\textbf{\panel}};
      \node[inner sep=0pt] at (0,9.37) {$\cost(e_k)$};
      \foreach \h/\s in {2/0.2,4/0.4,6/0.6,8/0.8}{
        \ifnum\h=6
          \draw[guide] (0,\h)--(1.55,\h);
        \else
          \draw[guide] (0,\h)--(5.55,\h);
        \fi
        \node[left] at (0,\h) {$\s$};
      }
      \foreach \k in {2,3,5} \node[below] at (\k,0) {$\k$};
      \foreach \k in {1,4} \node[below,text=pickblue] at (\k,0) {$\mathbf{\k}$};
    \end{scope}
  }
  \begin{scope}
    \foreach \k/\h in {1/8,2/6,3/3,4/2,5/1}{
      \ifnum\h>1
        \fill[pickblue!82] (\k-.34,1) rectangle (\k+.34,\h);
      \fi
      \path[layer] (\k-.34,0) rectangle (\k+.34,1);
    }
    \draw[guide] (1.5,6)--(2.34,6);
    \draw[gap] (1.5,6)--(1.5,8);
    \node[tag] at (1.56,7) {$d_1=0.2$};
    \draw[guide] (5.34,1)--(5.54,1);
    \draw[gap] (5.50,0)--(5.50,1);
    \node[tag] at (5.55,.59) {$d_5=0.1$};
  \end{scope}
  \draw[->,black!65,line width=.9pt] (5.91,4.58)--(7.03,4.58);
  \begin{scope}[xshift=8.22cm]
    \foreach \k/\h in {1/7,2/5,3/2,4/1}
      \fill[pickblue!82] (\k-.34,0) rectangle (\k+.34,\h);
    \path[layer] (.66,7) rectangle (1.34,8);
    \draw[guide] (1.46,5)--(2.34,5);
    \draw[gap] (1.5,5)--(1.5,8);
    \node[tag] at (1.56,6.5) {$d'_1=d_1+d_5=0.3$};
    \node[above,text=gaporange,inner sep=4.5pt] at (5,0) {$d'_5=0$};
  \end{scope}
  \foreach \offset in {0,8.22}{
    \begin{scope}[xshift=\offset cm]
      \draw[axis] (0,0)--(6,0) node[below right,inner sep=2.2pt] {$k$};
      \draw[axis] (0,0)--(0,8.74);
    \end{scope}
  }
  \begin{scope}[xshift=8.22cm]
    \fill[gaporange] (5,0) circle (1.5pt);
  \end{scope}
  % The change in the expression from the moving-drops lemma.
  \node[text=pickblue] at (2.95,-2.12)
     {$c(X_1)+x_1 T(c)=1$};
  \begin{scope}[xshift=8.22cm]
    \node[text=pickblue] at (2.95,-2.12)
       {$c'(X_1)+x_1 T(c')=31/30$};
  \end{scope}
  \draw[pickblue,->,line width=.8pt] (5.98,-2.23)--(7.82,-2.23);
  \node[above,text=pickblue,inner sep=2pt] at (6.90,-2.23) {$+1/30$};
\end{tikzpicture}
% Use a period after the figure number only within this float.
\makeatletter
\long\def\@makecaption#1#2{\vskip\abovecaptionskip\noindent#1.\ #2\par\vskip\belowcaptionskip}
\makeatother
\caption{An illustration of moving the drop $d_5$ from rank~$5$ to rank~$1$ for $n=2$ and $x_1=1/3$.
Of the four chores that lose the orange layer, only $e_4$ belongs to $X_1=\{e_1,e_4\}$.}
\label{fig:drop-shift}
\end{figure}

\begin{lemma}\label{lem:moving-drops}
For any $c\in\mathcal C$ and ranks $0\le j<k$ with $D_i(j)\ge D_i(k)$, moving a drop $d_k>0$ from rank $k$ to rank $j$ (deleting it if $j=0$) yields $c'\in\mathcal C$ satisfying
\begin{equation*}
 \bigl(c'(X_i)+x_i\cdot T(c')\bigr)-\bigl(c(X_i)+x_i\cdot T(c)\bigr)
 =d_k\cdot\bigl(D_i(j)-D_i(k)\bigr)\ge0.
\end{equation*}
\end{lemma}
\begin{proof}
We denote by $d'_\ell$ the drops of the resulting cost vector $c'$.
By construction, we have $d'_k=0$, $d'_j=d_j+d_k$ when $j\ge1$, and $d'_\ell=d_\ell$ for all other ranks $\ell\ge1$.
Thus, all drops $d'_\ell$ remain nonnegative, which ensures that $c'$ is nonnegative and nonincreasing.
Moreover, since $c'(e_\ell)=\sum_{s\ge\ell}d'_s$, the costs of chores $e_{j+1},\ldots,e_k$ decrease by $d_k$ and all other costs remain unchanged (see Figure~\ref{fig:drop-shift}).
Because no chore cost increases, $c'$ fits in the same $n$ bins as $c$, and hence, $c'\in\mathcal C$.
In~\eqref{eq:finrate}, the only nonzero differences $d'_\ell-d_\ell$ are $d'_k-d_k=-d_k$ and, when $j\ge1$, $d'_j-d_j=d_k$.
Since $D_i(0)=0$, $d_k>0$, and $D_i(j)\ge D_i(k)$, both cases $j=0$ and $j\ge1$ yield
\begin{equation*}
 \bigl(c'(X_i)+x_i\cdot T(c')\bigr)-\bigl(c(X_i)+x_i\cdot T(c)\bigr)
 =\sum_{\ell\ge1}D_i(\ell)\cdot(d'_\ell-d_\ell)
 =d_k\cdot\bigl(D_i(j)-D_i(k)\bigr)\ge0. \qedhere
\end{equation*}
\end{proof}

We now show that condition~\eqref{eq:fincover} allows a single-step extension from length $p$ to length $p+1$ while preserving both the discrepancy bounds $b_i$ and feasibility at ratio $r$.

\begin{lemma}\label{lem:onestep}
If $x_i$ are feasible at ratio $r$ on a length-$p$ prefix and~\eqref{eq:fincover} holds at $k=p+1$, the prefix extends to length $p+1$ at ratio $r$ with $D_i(p+1)\le b_i$ for all $i$.
\end{lemma}
\begin{proof}
We show that there exists an agent that can receive $e_{p+1}$ without exceeding her discrepancy bound.
On the prefix of length $p$, each of the first $p$ chores is assigned to one agent, so $\sum_{i\in N}t_i(p)=p$.
Meanwhile, condition~\eqref{eq:fincover} at $k=p+1$ states that
\begin{equation*}
 \sum_{i\in N}\floor*{(p+1)\cdot x_i+b_i}\ge p+1>p=\sum_{i\in N}t_i(p).
\end{equation*}
Therefore, there exists at least one agent $i\in N$ with $t_i(p)<\floor*{(p+1)\cdot x_i+b_i}$.
Because both sides are integers, assigning chore $e_{p+1}$ to this agent $i$ gives
\begin{equation*}
 t_i(p+1)=t_i(p)+1\le\floor*{(p+1)\cdot x_i+b_i}\le(p+1)\cdot x_i+b_i,
\end{equation*}
and hence, $D_i(p+1)=t_i(p+1)-(p+1)\cdot x_i\le b_i$.
For every other agent $j\ne i$, she does not receive chore $e_{p+1}$, so $t_j(p+1)=t_j(p)$.
Since $x_j\ge0$ and $D_j(p)\le b_j$, we obtain
\begin{equation*}
 D_j(p+1)=t_j(p)-(p+1)\cdot x_j\le t_j(p)-p\cdot x_j=D_j(p)\le b_j.
\end{equation*}

We next verify feasibility in~\eqref{eq:finrate} for every agent $i\in N$ and every cost vector $c\in\mathcal C$ of length $p+1$ (with drops $d_1,\ldots,d_{p+1}\ge0$ and $d_{p+1}=c(e_{p+1})$).
Note that if $d_{p+1}=0$, then $c(e_{p+1})=0$, so $c$ already lies on the prefix of length $p$ and~\eqref{eq:finrate} holds by assumption.
Otherwise, $d_{p+1}>0$.
We choose a rank $j\in\{0,\ldots,p\}$ attaining $D_i(j)=b_i\ge D_i(p+1)$ and move $d_{p+1}$ from rank $p+1$ to rank $j$ (deleting it if $j=0$).
By Lemma~\ref{lem:moving-drops}, the resulting cost vector $c'$ belongs to $\mathcal C$ and satisfies $c(X_i)+x_i\cdot T(c)\le c'(X_i)+x_i\cdot T(c')$.
Moreover, $c'(e_{p+1})=c(e_{p+1})-d_{p+1}=0$, so $c'$ lies on the prefix of length $p$.
Since $x_i$ is feasible on the prefix of length $p$, we obtain 
\begin{equation*}
 c(X_i)+x_i\cdot T(c)\le c'(X_i)+x_i\cdot T(c')\le r.
\end{equation*}
Thus, the extended prefix of length $p+1$ remains feasible at ratio $r$.
\end{proof}

Therefore, when condition~\eqref{eq:fincover} holds for all $k>p$, we can apply Lemma~\ref{lem:onestep} inductively to extend the prefix indefinitely.
Moreover, when the rates are rational, checking finitely many ranks suffices to obtain a repeating block.

\begin{lemma}\label{lem:completion}
For rates $x_i$ feasible at ratio $r$ on a length-$p$ prefix, condition~\eqref{eq:fincover} for all $k>p$ yields an infinite extension at ratio $r$.
Moreover, when $\sum_i x_i\ge1$ with common denominator $q$, requiring~\eqref{eq:fincover} only for $p<k<q$ yields a length-$q$ repeating block at ratio $r$.
\end{lemma}
\begin{proof}
For the first claim, maintaining $D_i(k)\le b_i$ keeps $\max_{0\le j\le k-1}\{D_i(j)\}=b_i$ for every agent $i\in N$.
We therefore apply Lemma~\ref{lem:onestep} inductively for $k=p+1,p+2,\ldots$.
Every inductive step extends the sequence by one rank with $D_i(k)\le b_i$ and preserves feasibility at ratio $r$ on every finite prefix.

For the second claim, suppose the rates $x_i$ are rational with common denominator $q$ and satisfy $\sum_{i\in N}x_i\ge1$.
Then $q\cdot x_i$ is a nonnegative integer for every $i\in N$.
For ranks $p<k\le p+q$, we define the integer upper bound
\begin{equation*}
 \widehat{t}_i(k)=\min\left\{\floor*{k\cdot x_i+b_i},\,t_i(p)+q\cdot x_i\right\}.
\end{equation*}
Since $x_i\ge0$, the quantity $\widehat{t}_i(k)$ is nondecreasing in $k$.
We verify that $\sum_{i\in N}\widehat{t}_i(k)\ge k$ for every $p<k\le p+q$ by considering two cases.
\begin{itemize}
    \item If $k<q$, since $t_i$ is nondecreasing and $x_i\ge0$, every $0\le j\le p$ satisfies $D_i(j)=t_i(j)-j\cdot x_i\le t_i(p)$, so $b_i\le t_i(p)$.
    Combined with $k<q$, this gives $\floor*{k\cdot x_i+b_i}\le k\cdot x_i+b_i\le t_i(p)+q\cdot x_i$.
    Thus, $\widehat{t}_i(k)=\floor*{k\cdot x_i+b_i}$ for every $i\in N$, and condition~\eqref{eq:fincover} yields $\sum_{i\in N}\widehat{t}_i(k)\ge k$.
    \item Otherwise, we have $k\ge q$, so $0\le k-q\le p$ and $D_i(k-q)\le b_i$ by definition of $b_i$, which rearranges to $t_i(k-q)+q\cdot x_i\le k\cdot x_i+b_i$.
    Because $t_i(k-q)+q\cdot x_i$ is an integer, it is at most $\floor*{k\cdot x_i+b_i}$.
    Since $k-q\le p$, it is also at most $t_i(p)+q\cdot x_i$.
    Hence, $\widehat{t}_i(k)\ge t_i(k-q)+q\cdot x_i$ for every $i\in N$.
    Summing over $i\in N$ and using $\sum_{i\in N}t_i(k-q)=k-q$ together with $\sum_{i\in N}x_i\ge1$ gives
    \begin{equation*}
     \sum_{i\in N}\widehat{t}_i(k)
     \ge\sum_{i\in N}t_i(k-q)+q\cdot\sum_{i\in N}x_i
     \ge(k-q)+q=k.
    \end{equation*}
\end{itemize}

At each rank $k=p+1,\ldots,p+q$, we have $\sum_{i\in N}t_i(k-1)=k-1<k\le\sum_{i\in N}\widehat{t}_i(k)$, so some agent $i\in N$ satisfies $t_i(k-1)<\widehat{t}_i(k)$.
We assign chore $e_k$ to this agent $i$.
Since $\widehat{t}_j$ is nondecreasing, this maintains $t_i(k)\le\widehat{t}_i(k)$ for all $i\in N$ and all $p<k\le p+q$.
In particular, $D_i(k)\le b_i$ holds throughout the first block, and agent $i$ receives $t_i(p+q)-t_i(p)\le\widehat{t}_i(p+q)-t_i(p)\le q\cdot x_i$ picks inside it.
We now repeat the block $(a_{p+1},\ldots,a_{p+q})$ indefinitely.
Every interval of $q$ consecutive ranks after $p$ contains one full copy of this block, so it adds at most $q\cdot x_i$ picks for agent $i$.
Any rank $k>p$ can be written as $k=k_0+s\cdot q$ with $p<k_0\le p+q$ and integer $s\ge0$, which yields
\begin{equation*}
 D_i(k)=t_i(k_0+s\cdot q)-(k_0+s\cdot q)\cdot x_i
 \le\bigl(t_i(k_0)+s\cdot q\cdot x_i\bigr)-(k_0+s\cdot q)\cdot x_i
 =D_i(k_0)\le b_i.
\end{equation*}
Thus, $D_i(k)\le b_i$ holds for every $i\in N$ and every $k>p$.
As in the proof of Lemma~\ref{lem:onestep}, feasibility on the prefix of length $p$ then implies feasibility at ratio $r$ on every finite prefix of the infinite sequence by induction on the prefix length.
\end{proof}

\subsection{The Computation of an Optimal Sequence}\label{sec:vertices}

For a fixed packing of $p$ chores into $n$ bins, we write $P_j(k)$ for the number of the first $k$ chores placed in bin $j$.
A nonincreasing cost vector $c$ fits in this packing if and only if its $p$ consecutive differences $d_1,\ldots,d_p$ satisfy the $n+p$ linear inequalities
\begin{equation*}
 d_k\ge0\qquad \forall k\in [p],\qquad \sum_{k=1}^p P_j(k)\cdot d_k\le1\qquad \forall j\in [n].
\end{equation*}
Because every chore lies in some bin, each difference satisfies $0\le d_k\le1$, so these $n+p$ constraints define a bounded polytope in $\mathbb{R}^p$.
Since both the load $c(X_i)$ and the unused capacity $T(c)$ are affine in $(d_1,\ldots,d_p)$, the maximum in~\eqref{eq:finrate} is attained at a vertex, which is determined by choosing $p$ linearly independent tight constraints from the $n+p$ inequalities.
At most $n$ of these tight constraints can come from the bins, so at least $p-n$ must be of the form $d_k=0$.
Consequently, at every vertex, at most $n$ differences $d_k$ are strictly positive.

We enumerate the finitely many packings and their rational vertices, including the empty vector. Below we describe how to do this by enumerating the drop ranks and bin counts.
The maximum load over these vertices and agents equals the ratio of the prefix.
For each agent, the minimum in~\eqref{eq:maxrate} over vertices with $T(c)>0$ yields a vertex witness, since feasibility in~\eqref{eq:finrate} can be checked at the vertices.

\paragraph{Algorithm Overview.}
Algorithm~\ref{alg:optimal} iterates over prefix lengths $p=1,2,\ldots$.
In each iteration, it constructs the finite set $\mathcal{V}_p$ of packing vertices of length at most $p$ and finds the minimum achievable ratio $r$ among all length-$p$ sequences $a\in N^p$.
For each minimizing sequence $a$, it computes the rate limits $x_i$ via~\eqref{eq:maxrate}, checks whether $\sum_{i\in N}x_i\ge1$, and computes their least common denominator $q$ together with the prefix discrepancy bounds $b_i$.
If condition~\eqref{eq:fincover} holds for all $p<k<q$, the algorithm greedily constructs a repeating block of length $q$ by Lemma~\ref{lem:completion} and returns the optimal ratio, prefix, and repeating block.

\begin{algorithm}[H]
\caption{Computing $\alpha_n$ and an optimal allocation sequence}\label{alg:optimal}
\begin{algorithmic}[1]
\Require Agent set $N=[n]$ with $n\ge2$
\Ensure Optimal ratio $\alpha_n$, prefix $(a_1,\ldots,a_p)$, and repeating block $(a_{p+1},\ldots,a_{p+q})$
\For{$p=1,2,\ldots$}
  \State $\mathcal{V}_p\gets$ packing vertices of length $\le p$ \Comment{incl.\ empty vector}
  \State $r\gets\min_{a\in N^p}\bigl\{\max_{i\in N,\,c\in\mathcal{V}_p}\{c(X_i)\}\bigr\}$ \Comment{evaluated on $a$}
  \ForAll{$a\in N^p$ with $\max_{i\in N,\,c\in\mathcal{V}_p}\{c(X_i)\}=r$}
    \State $x_i\gets\min_{c\in\mathcal{V}_p:\,T(c)>0}\bigl\{(r-c(X_i))/T(c)\bigr\}\qquad \forall i\in N$ \Comment{\eqref{eq:maxrate}}
    \State \textbf{if} $\sum_{i\in N}x_i<1$ \textbf{then continue}
    \State $q\gets\mathrm{lcd}(x_1,\ldots,x_n)$ \Comment{least common denominator}
    \State $b_i\gets\max_{0\le j\le p}\{t_i(j)-j\cdot x_i\}\qquad \forall i\in N$
    \State \textbf{if} $\exists\,k\in(p,q):\ \sum_{i\in N}\floor*{k\cdot x_i+b_i}<k$ \textbf{then continue}
    \For{$k=p+1,\ldots,p+q$} \Comment{Lemma~\ref{lem:completion}}
      \State $a_k\gets$ any $i\in N$ with $t_i(k-1)<\min\bigl\{\floor*{k\cdot x_i+b_i},\,t_i(p)+q\cdot x_i\bigr\}$
    \EndFor
    \State \Return $\bigl(r,\,(a_1,\ldots,a_p),\,(a_{p+1},\ldots,a_{p+q})\bigr)$
  \EndFor
\EndFor
\end{algorithmic}
\end{algorithm}

% \begin{example}
% With two agents, the optimal ratio is one for each of the first three lengths.
% For $p=3$, the sequence $(1,2,2)$ attains this ratio since two chores must share a bin and hence, $c(e_2)+c(e_3)\le1$.
% The cost vectors $(1)$ and $(1/2,1/2,1/2)$ leave unused capacity and give agents $1$ and $2$, respectively, load one.
% Thus, both rate limits are zero and the search continues.
% At length four the optimum increases to $4/3$.
% If the agent receiving rank $1$ receives another rank, the cost vector $(1,1/3,1/3,1/3)$ gives her load at least $4/3$.
% Otherwise, four halves give the other agent load $3/2$.
% For the matching upper bound, the sequence $(1,2,2,1)$ satisfies
% $t_1(k)\le k/3+2/3$ and $t_2(k)\le 2\cdot k/3$ for $1\le k\le4$.
% By~\eqref{eq:finrate} the rates $1/3$ and $2/3$ are feasible at $4/3$.
% The vector $(1)$ bounds the first rate by $1/3$, and the empty vector bounds the second by $2/3$.
% They sum to one and have common denominator $q=3\le p$, so there are no further ranks to check.
% Lemma~\ref{lem:completion} appends the repeating block $(2,2,1)$.
% The prefix $(1,2,2,1)$ followed by copies of $(2,2,1)$ is simply $(1,2,2)$ repeated from the start. Thus, $\alpha_2=4/3$.
% \end{example}

The search over sequences can be expensive as $n$ grows.
For a \emph{given} sequence of length $p$, however, we can compute its ratio and all rate limits at that ratio in $(p+1)^{O(n^2)}$ time.
As shown above, a packing vertex has at most $n$ drops.
We enumerate their ranks and, for each interval between successive drop ranks starting from zero, the numbers of chores placed in the $n$ bins.
The counts within each interval must sum to its length.
They determine all coefficients $P_j(k)$ at drop ranks $k$, and any such counts are realized by assigning each interval's chores.

For $s$ drops, we choose $s$ linearly independent tight bin constraints, solve for the positive differences, and check all the bin constraints.
We include the empty vector separately.
There are at most $n$ ranks and $n^2$ counts to specify, each with at most $p+1$ choices.
Only $n$ bin constraints are available, and the linear systems have dimension at most $n$ and integer entries bounded by $p$.
Solving these systems and comparing the resulting rational values therefore fit the stated bound.

\subsection{Termination and Running Time}\label{sec:termination}

Section~\ref{sec:vertices} presented Algorithm~\ref{alg:optimal}, leaving open whether the search terminates and how fast the procedure runs.
In this subsection, we prove that Algorithm~\ref{alg:optimal} always terminates, complete the proof of Theorem~\ref{thm:finite}, and establish the running time bound (Theorem~\ref{thm:fixedtime}).
To this end, we first show that every agent on an infinite sequence admits a finite vertex witness attaining her rate limit $x_i$ (Lemma~\ref{lem:stabilize}), and that the last positive rank of any finite witness attains her maximum discrepancy over the entire sequence (Lemma~\ref{lem:witness-max}).
Because a witness achieves equality in~\eqref{eq:finrate} with unused capacity, its load alone can lie strictly below $\alpha_n$, so we separately show that some finite cost vector attains load $\alpha_n$ (Lemma~\ref{lem:attained}).

\begin{lemma}\label{lem:stabilize}
On an infinite sequence of ratio at most $r$, each agent has a finite vertex witness at her rate limit $x_i$.
\end{lemma}
\begin{proof}
We fix an agent $i\in N$.
For each prefix length $\ell\ge1$, we recall from Definition~\ref{def:feasible-rate} that $x_i^{(\ell)}$ is the rate limit of agent $i$ at ratio $r$ on the first $\ell$ ranks.
By~\eqref{eq:maxrate} and Section~\ref{sec:vertices}, this infimum is attained by some rational vertex witness $c^{(\ell)}\in\mathcal V_\ell$ with $T(c^{(\ell)})>0$ (the empty vector always has $T(c)=n>0$, so the set is nonempty).
As shown in Section~\ref{sec:rates}, the sequence $x_i^{(\ell)}$ is nonincreasing and satisfies $\lim\limits_{\ell\to\infty} x_i^{(\ell)}=x_i$.

Every vertex witness $c^{(\ell)}$ has at most $n$ positive drops.
By the pigeonhole principle, some drop count $u\in\{0,1,\ldots,n\}$ occurs for infinitely many $\ell$.
If $u=0$, then the empty vector already attains $x_i^{(\ell)}=r/n$ infinitely often, so $x_i=r/n$ and the empty vector is a finite vertex witness.
Otherwise, we pass to a subsequence on which every $c^{(\ell)}$ has $u$ positive drops, with ranks ordered as $k_1^{(\ell)}<\cdots<k_u^{(\ell)}$ and corresponding drop sizes $d_1^{(\ell)},\ldots,d_u^{(\ell)}>0$.
For each coordinate $j=1,\ldots,u$ in turn, we pass to a further subsequence on which $k_j^{(\ell)}$ is either equal to a fixed constant $k_j$ or tends to infinity.
Since the ranks are strictly increasing, the constant coordinates form a prefix $k_1<\cdots<k_{u'}$ for some $u'\in\{0,\ldots,u\}$, while $k_j^{(\ell)}\to\infty$ for all $j>u'$.
We set $p=k_{u'}$ (taking $p=0$ if $u'=0$).

We claim that $x_i^{(p)}=x_i$.
Clearly $x_i^{(p)}\ge x_i$.
Toward a contradiction, we assume $x_i^{(p)}>x_i$ and pick any rate $v$ with $x_i<v\le x_i^{(p)}$ so that $v$ is feasible on the prefix of length $p$.
By Lemma~\ref{lem:freq}, $\limsup_{k\to\infty}\{t_i(k)/k\}\le x_i<v$, so $t_i(k)-k\cdot v<0$ for all sufficiently large $k$.
Because $x_i^{(\ell)}\to x_i<v$ and $k_j^{(\ell)}\to\infty$ for every $j>u'$, we can choose an index $\ell$ in our subsequence such that $x_i^{(\ell)}<v$ and $t_i(k_j^{(\ell)})-k_j^{(\ell)}\cdot v<0$ for all $j>u'$.
Since $c^{(\ell)}$ is a witness for $x_i^{(\ell)}$ with $T(c^{(\ell)})>0$, we have $c^{(\ell)}(X_i)+v\cdot T(c^{(\ell)})>c^{(\ell)}(X_i)+x_i^{(\ell)}\cdot T(c^{(\ell)})=r$.
Rewriting the left-hand side by~\eqref{eq:finrate} gives
\begin{equation*}
 n\cdot v+\sum_{j=1}^{u}\left(t_i(k_j^{(\ell)})-k_j^{(\ell)}\cdot v\right)\cdot d_j^{(\ell)}>r.
\end{equation*}
Every term with $j>u'$ is strictly negative because $d_j^{(\ell)}>0$.
We form a new cost vector $\widetilde c$ by setting the drop at rank $k_j^{(\ell)}$ to zero for every $j>u'$ and keeping only the drops at the constant ranks $k_1,\ldots,k_{u'}\le p$.
This only lowers chore costs while preserving nonnegative drops, so $\widetilde c\in\mathcal C$ lies on the prefix of length $p$ (and is the empty vector if $u'=0$).
Because every removed term is strictly negative, we obtain $\widetilde c(X_i)+v\cdot T(\widetilde c)>r$, contradicting the feasibility of $v$ on the prefix of length $p$.
Hence, $x_i^{(p)}=x_i$, and the vertex witness $c^{(p)}$ attains $x_i$.
\end{proof}

We next show that the last positive rank of any finite witness attains the maximum discrepancy over the entire infinite sequence (taking $h=0$ for the empty vector).

\begin{lemma}\label{lem:witness-max}
On an infinite sequence of ratio at most $r$, any finite witness of agent $i$ at her rate limit $x_i$ with last positive rank $h$ satisfies $D_i(h)=\max_{k\ge0}\{D_i(k)\}$.
\end{lemma}
\begin{proof}
We take a finite witness $c$ of agent $i$ at rate $x_i$ with last positive rank $h$, so that $T(c)>0$ and $n\cdot x_i+\sum_{\ell=1}^{h}D_i(\ell)\cdot d_\ell=r$.
Here $D_i(0)=0$.
To verify that $D_i(k)\le D_i(h)$ for every $k\ne h$, we consider two cases.
\begin{itemize}
    \item If $k<h$ (so $h\ge1$ and $d_h>0$) and $D_i(k)>D_i(h)$, then by Lemma~\ref{lem:moving-drops}, moving $d_h$ from rank $h$ to rank $k$ (deleting it if $k=0$) preserves membership in $\mathcal C$ and strictly increases the left-hand side of~\eqref{eq:finrate} beyond $r$, contradicting the feasibility of $x_i$.
    \item Otherwise, we have $k>h$, and we fix a packing of $c$ into $n$ bins with residual capacities $s_1,\ldots,s_n$ satisfying $\sum_{j=1}^n s_j=T(c)>0$.
    We choose $\eta>0$ with $\eta\le T(c)/(k-h+n)$ and, if $h\ge1$, also $\eta\le c(e_h)=d_h$.
    Since $\sum_{j=1}^n\floor*{s_j/\eta}\ge\sum_{j=1}^n(s_j/\eta-1)=T(c)/\eta-n\ge k-h$, we can append $k-h$ chores of cost $\eta$ after rank $h$ inside the residual space of the bins.
    The resulting cost vector $c'$ is nonnegative and nonincreasing, so $c'\in\mathcal C$.
    Compared to $c$, its drop at rank $k$ increases by $\eta$ and (if $h\ge1$) its drop at rank $h$ decreases by $\eta$.
    By~\eqref{eq:finrate}, the left-hand side changes by $\eta\cdot(D_i(k)-D_i(h))$.
    If $D_i(k)>D_i(h)$, then $c'(X_i)+x_i\cdot T(c')>r$, again contradicting the feasibility of $x_i$.
\end{itemize}
Therefore, we conclude that $D_i(h)=\max_{k\ge0}\{D_i(k)\}$.
\end{proof}

Before proving Theorem~\ref{thm:finite}, we show that no infinite sequence of ratio at most $\alpha_n$ can keep every finite load strictly below $\alpha_n$.

\begin{lemma}\label{lem:attained}
On any infinite sequence of ratio at most $\alpha_n$, some agent $i\in N$ attains $c(X_i)=\alpha_n$ on some finite cost vector $c\in\mathcal C$.
\end{lemma}
\begin{proof}
We write $r=\alpha_n$.
Toward a contradiction, we assume that $c(X_i)<r$ for every agent $i\in N$ and every finite cost vector $c\in\mathcal C$.
By Lemma~\ref{lem:stabilize}, each agent $i$ has a finite vertex witness $c^i$ at her rate limit $x_i$, and $c^i(X_i)<r$ implies $x_i=(r-c^i(X_i))/T(c^i)>0$.

We first claim that $\sum_i x_i=1$.
By Lemma~\ref{lem:freq}, it suffices to rule out $\sum_i x_i>1$.
In that case, we decrease each rate slightly to $v_i>0$ so that $\sum_i v_i>1$, and we choose $p$ large enough that $\sum_i\floor*{k\cdot v_i}\ge k$ for every $k>p$.
On the first $p$ ranks, every vertex satisfies~\eqref{eq:finrate} strictly at the reduced rates, including vertices with $T(c)=0$ by our assumption.
Since there are finitely many vertices, the reduced rates are feasible on this prefix at some ratio strictly below $r$.
Lemma~\ref{lem:completion} then yields an infinite sequence of ratio below $\alpha_n$, a contradiction.

Because $\sum_i x_i=1$, the witnesses satisfy $\sum_i(r-c^i(X_i))/T(c^i)=1$.
This linear equation has rational coefficients and positive slope in $r$, so $r$ and all rates $x_i$ are rational.
We take a common denominator $q$ of the rates and set $b_i=\max_{k\ge0}\{D_i(k)\}$, which exists and is attained by the last positive rank of $c^i$ by Lemma~\ref{lem:witness-max}.

We next show that no agent attains $b_i$ infinitely often.
Indeed, starting from a packing of $c^i$, we pick a bin with unused capacity and fill it completely with a block of equal chores ending at a sufficiently late rank $k$ attaining $b_i$ (so that the new chore cost $\delta$ does not exceed the preceding one, if any).
If $h$ is the previous last positive rank (also attaining $b_i$), this block covers $h+1,\ldots,k$ and changes the left-hand side of~\eqref{eq:finrate} by $\delta\cdot(D_i(k)-D_i(h))=0$.
At most $n$ repetitions fill all bins and yield a finite cost vector with load $r$, a contradiction.

Thus, $t_i(k)<k\cdot x_i+b_i$ holds for every agent $i$ at all sufficiently large $k$.
Consequently, $\sum_i\left(\ceil*{k\cdot x_i+b_i}-1\right)\ge k$ holds for all sufficiently large $k$, and hence, for every $k\ge1$, since adding $q$ to $k$ increases both sides by $q$.

We denote by $h_i$ the first rank attaining $b_i$ and set $t=\max_i\{h_i\}$.
Here $t>0$, because the first agent has rate at most $r/n<1$ by the empty vector.
We keep the first $t-1$ ranks of our sequence and assign all later ranks greedily under the strict bounds $t_i(k)\le\ceil*{k\cdot x_i+b_i}-1$.
This succeeds because these integer bounds are nondecreasing, sum to at least $k$ for every $k\ge t$, and satisfy $t_i(t-1)<t\cdot x_i+b_i$ (as $x_i>0$).

On the new sequence, every cost vector with a drop at or after $t$ satisfies~\eqref{eq:finrate} strictly at rate $x_i$.
Indeed, by Lemma~\ref{lem:moving-drops}, moving all drops at or after $t$ back to $h_i$ on the old sequence (deleting them if $h_i=0$) preserves membership in $\mathcal C$ and strictly increases the left-hand side of~\eqref{eq:finrate}, because every moved drop shifts from a coefficient strictly below $b_i$ to $b_i$.
Cost vectors ending before $t$ are unchanged.
Thus, all old rates $x_i$ remain feasible on the new sequence, and all finite loads remain strictly below $r$.

Finally, for an agent $i$ with $h_i=t$, no cost vector ending before $t$ can be a witness at $x_i$ by Lemma~\ref{lem:witness-max} on the old sequence.
By Lemmas~\ref{lem:stabilize} and~\ref{lem:witness-max} on the new sequence, her rate limit therefore strictly increases.
The new rate limits sum to more than one, contradicting the first part of the proof.
\end{proof}

We can now complete the proof of Theorem~\ref{thm:finite} directly from Lemmas~\ref{lem:stabilize}, \ref{lem:witness-max}, and~\ref{lem:attained}.

\begin{proof}[Proof of Theorem~\ref{thm:finite}]
If Algorithm~\ref{alg:optimal} stops at length $p$ with ratio $r$, then $\alpha_n\le r$ by Lemma~\ref{lem:completion} and $r\le\alpha_n$ by Lemma~\ref{lem:picking}, so $r=\alpha_n$.
To prove termination and rationality, we write $r=\alpha_n$ and take the infinite sequence from Section~\ref{sec:prelim} whose every prefix extends to arbitrarily long finite optimal sequences.
By Lemma~\ref{lem:attained}, some finite cost vector attains load $r$, and by Lemma~\ref{lem:stabilize}, each agent has a finite vertex witness.
We choose a prefix containing this cost vector and one vertex witness per agent, and we take a finite optimal extension of this prefix, say of length $m_0$.
Because the extension attains load $r$ and has ratio at most $\alpha_n=r$, its ratio equals $r$.
Hence, every sequence of length $m_0$ has ratio at least $r$, and $r$ is rational because it is the maximum of finitely many rational vertex loads on this extension.

The length-$m_0$ prefix of our infinite sequence is therefore optimal.
The rate limits of this prefix agree with those of the infinite sequence (by the witnesses), are rational by~\eqref{eq:maxrate}, and sum to at least one by Lemma~\ref{lem:freq}.
By Lemma~\ref{lem:witness-max}, each agent's maximum discrepancy is already attained at the last positive rank of her witness, hence, on this prefix.
Thus, condition~\eqref{eq:fincover} holds at every rank $k>m_0$, and Algorithm~\ref{alg:optimal} stops by length $m_0$.
\end{proof}

Termination of Algorithm~\ref{alg:optimal} immediately yields a computable running time bound for producing an optimal picking order for any number of chores $m$.

\begin{theorem}\label{thm:fixedtime}
For a computable function $f$, we can compute $\alpha_n$ and a sequence attaining $\alpha_n$ for $m$ chores in $f(n)+O(m)$ time, writing each agent index in $O(1)$ time.
\end{theorem}
\begin{proof}
Algorithm~\ref{alg:optimal} takes only $n$ as input.
In each iteration $p$, it enumerates finitely many packing vertices and length-$p$ sequences, evaluates~\eqref{eq:maxrate} and~\eqref{eq:fincover} using rational arithmetic, and if the extension condition holds, constructs a finite repeating block of length $q$.
By Theorem~\ref{thm:finite}, the algorithm terminates at some finite length $p$, so its total running time to compute $\alpha_n$, the prefix $(a_1,\ldots,a_p)$, and the repeating block $(a_{p+1},\ldots,a_{p+q})$ is a computable function $f(n)$.
Given any $m\ge1$, we form the first $m$ entries of the infinite sequence by taking $(a_1,\ldots,a_p)$ followed by copies of $(a_{p+1},\ldots,a_{p+q})$ and output them in reverse order to obtain the picking order for $m$ chores.
Since writing each agent index takes $O(1)$ time, this second phase runs in $O(m)$ time.
\end{proof}

Once Theorem~\ref{thm:fixedtime} outputs the picking order for $m$ chores, executing the allocation from the agents' ranking lists requires $O(nm)$ additional time.
Indeed, we maintain a pointer for each agent to her least costly remaining chore and advance the pointer past chores that have already been taken, so every ranking list is scanned at most once.

\subsection{Computing the Optimal Ratios for Small $n$}\label{sec:counting}

In this subsection, we give a high-level overview of how to compute the ratios in Table~\ref{tab:values} without running the brute-force search of Algorithm~\ref{alg:optimal}, which inspects all $n^p$ sequences at every length $p$ and becomes impractical even for small $n$.

The key idea is monotonicity in a target ratio $R$: a valid picking sequence exists for every $R\ge\alpha_n$, and none exists for any $R<\alpha_n$.
In practice, binary search over $R\in[1,1.6]$ finds a candidate  $R$.
We then prove $\alpha_n=R$ from both sides by bounding the cumulative picks $t_i(k)$.

For the lower bound $\alpha_n\ge R$, we assume that a ratio strictly below $R$ is achievable and use selected cost vectors to upper bound how many chores every agent can receive by various ranks.
Whenever these bounds sum to $k$, the identity $\sum_{i\in N}t_i(k)=k$ pins down every agent's count at rank $k$, which feeds into later ranks until the bounds sum to less than $k$, a contradiction.

For the matching upper bound $\alpha_n\le R$, we instead prescribe safe pick quotas and rates for every agent (guided by the lower-bound counts) and assign chores greedily so that the quotas cover every rank while keeping every agent's cost at most $R$, producing a short repeating block.
More concretely, every agent $i$ receives a list of positive ranks $t_1\le\cdots\le t_\ell$ and a rate $v_i\ge0$ satisfying the feasibility condition of Appendix~\ref{sec:lists}.
With $t_0=0$, allowing $s$ picks by rank $t_s$ and further picks at rate $v_i$ permits agent $i$ at most $\floor*{F_i(k)}$ picks through rank $k$, where
\begin{equation*}
 F_i(k)=k\cdot v_i+\max_{s:\,t_s\le k}\left\{s-t_s\cdot v_i\right\}.
\end{equation*}
Thus, $F_i(k)$ replaces the fixed prefix bound $b_i$ of Section~\ref{sec:extensiontest} with a nondecreasing step term, directly paralleling the continuous envelope $F(y)=p\cdot y+S(y)$ used in Section~\ref{sec:limit} to determine $\beta$.

In Appendix~\ref{app:examples}, we apply the two-sided verification procedure described above to each $n\in\{2,\ldots,10\}$.

\section{The Limit of the Optimal Ratios}\label{sec:limit}

In this section, we study the asymptotic behavior of $\alpha_n$ as $n$ grows and show that it converges to a computable constant $\beta\approx1.527$.

\begin{theorem}\label{main}
The sequence $\alpha_n$ converges to a constant $\beta$ satisfying
\begin{equation*}
 1.52664<\beta\le1.526659,\qquad
 \beta-O\left(\frac1n\right)\le\alpha_n\le
 \beta+O\left(\frac{\log n}{n}\right).
\end{equation*}
\end{theorem}

To prove Theorem~\ref{main}, we formulate an optimization problem independent of $n$ and $m$ that defines $\beta$ over the finite horizon $B=2.65$, associate each type with an envelope (Lemma~\ref{records}), and establish the existence of a distribution over envelopes with a uniform surplus beyond $B$ (Proposition~\ref{extension}).
Section~\ref{sec:lowerround} converts an optimal allocation sequence for $n$ agents into a feasible solution to the optimization problem using Lemma \ref{lem:repair} to establish $\alpha_n\ge\beta-O(1/n)$.
The final subsection iteratively rounds the distribution in Proposition~\ref{extension} to $n$ agents to obtain $\alpha_n\le\beta+O(\log n/n)$, while Appendix~\ref{computability} approximates $\beta$ by linear programming (Theorem~\ref{thm:limitpoly}).

\subsection{An Optimization Problem for the Limit}\label{section::bridge1}

For any $n\ge 2$, we fix an optimal infinite allocation sequence $a=(a_1,a_2,\ldots)$ of approximation ratio $\alpha_n$. By Lemma~\ref{lem:freq}, there exist feasible rates $x_1,\ldots,x_n$ at ratio $\alpha_n$ satisfying $\sum_{i\in N}x_i=1$.

In any optimal allocation sequence, each agent receives exactly one of the first $n$ chores. 
We further observe that each agent receives at most four of the first $3n$ chores. 
To see this, consider a cost vector in which each of the first $3n$ chores has cost $1/3$ and all remaining chores have cost zero. 
Clearly, these chores can be packed into $n$ bins of capacity one. If some agent receives at least five of the first $3n$ chores, then her load is at least $5/3$, contradicting $\alpha_n\leq 1.6$~\cite{FH23}. Moreover, applying (\ref{eq:finrate}) to the empty cost vector gives $nx_i\le\alpha_n$ for every $i\in N$.

We explain the choice of $B=2.65$ in Section~\ref{sec:ratestoassignments}.
For each agent $i\in N$, let $r_1<\cdots<r_k$ be the ranks of the chores she receives among the first $\lfloor Bn\rfloor$ chores in the optimal allocation sequence $a$.
Due to the choice of $B$, the above observations imply that $1\le k\le 4$.
Moreover, for each agent $i$, let $p_i=nx_i$ be her scaled rate and $T_i=(t_1,\ldots,t_k)$ be her sequence of scaled ranks, where $t_j=r_j/n$ for all $j\in[k]$.

% We divide ranks by $n$ and multiply rates by $n$. In these units we assign one chore per agent on average by time one. For now we record only the ranks through time $B=2.65$. At any ratio below $5/3$, each agent receives exactly one of the first $n$ chores and at most four of the first $3\cdot n$ chores, as follows from considering $n$ units and $3\cdot n$ thirds, respectively.

\begin{definition}\label{def::type}
A \emph{type} $(T,p)$ consists of a nondecreasing sequence of scaled ranks $T=(t_1,\ldots,t_k)$ and a scaled rate $p$ satisfying
\begin{equation*}
 1\le k\le4,\qquad 0\le t_1\le1,\qquad
 1\le t_2\le\cdots\le t_k\le B,\qquad 0\le p\le2.
\end{equation*}
For any $y\ge 0$, we denote by $N_T(y)$ and $N_T(y-)$ the numbers of scaled ranks in $T$ that are at most $y$ and strictly less than $y$, respectively, counting repeated entries separately.
% Missing coordinates are omitted, and $N_T(y)$ denotes the number of ranks in $T$ at most $y$.
\end{definition}

Although the scaled ranks of an agent are distinct for every finite $n$, they may coincide in the limit.
For any $y\in [0,B]$ and an agent $i$ chosen uniformly at random from $N$, since there are exactly $\lfloor ny\rfloor$ chores with scaled rank at most $y$ and $\sum_{i\in N}x_i=1$, we have $\mathbb E[N_{T_i}(y)]=\lfloor ny\rfloor/{n}$ and $E[p_i]=1$.

We next consider how to generalize condition (\ref{eq:finrate}) to a type $(T,p)$.
Recall that for any cost vector $c\in\mathcal C$, the feasibility of $x_i$ implies that
\begin{equation*}
c(X_i)+x_iT(c)
=c(X_i)+p_i\left(1-\frac{c(M)}n\right)
\le\alpha_n.
\end{equation*}
To express the first term in terms of scaled ranks, we need a function that specifies the cost of a chore at each scaled rank. For the second term, we need to determine the average unused capacity of the $n$ bins. 
We then represent both quantities using a single step function.

For any $c\in\mathcal C$, we define a step function $b(\cdot)$ by setting
\begin{equation*}
b(y)=c(e_k)\qquad \forall k\in [m],\qquad \forall y\in \left(\frac{k-1}{n},\frac{k}{n}\right],
\end{equation*}
and $b(y)=0$ for $y>m/n$. Observe that $b(\cdot)$ is a nonincreasing step function. Since each interval has length $1/n$, we have
\begin{equation*}
\int_0^\infty b(y)\,dy
=\frac{1}{n}\sum_{k=1}^m c(e_k)
=\frac{c(M)}{n}.
\end{equation*}

The above construction depends on $n$, since the length of each interval corresponding to a distinct positive cost must be a multiple of $1/n$.
To characterize the limit of $\alpha_n$ as $n\to\infty$, we need to generalize the above construction of $b$ so that it no longer depends on $n$. 

To this end, we give an equivalent description of $b(\cdot)$ using bin configurations.
A \emph{bin configuration} is a finite, possibly empty multiset of positive costs summing to at most one. We fix any packing of the chores into $n$ bins of capacity one.
Let $C_1,\ldots,C_\ell$ be the distinct bin configurations in this packing and $q_j$ be the fraction of bins with configuration $C_j$.
For each distinct cost $z>0$, let $h_j(z)$ denote its multiplicity in $C_j$. Since there are $n\sum_{j=1}^{\ell}q_jh_j(z)$ chores of cost $z$, the length of the interval on which $b$ takes value $z$ is $\sum_{j=1}^{\ell}q_jh_j(z)$, the expected multiplicity of $z$ in a uniformly chosen bin.

Observe that $\ell\le n$ and each $q_j$ is a multiple of $1/n$.
To generalize the feasibility condition (\ref{eq:finrate}) to a type $(T,p)$, we remove these two restrictions and consider all step functions $b$ constructed as follows.
For any integer $\ell\ge 1$, consider $\ell$ bin configurations $C_1,\ldots,C_\ell$ with probabilities $q_1,\ldots,q_\ell\ge 0$ satisfying $\sum_{j=1}^{\ell}q_j=1$.
For each distinct cost $z$, we associate an interval of length $\sum_{j=1}^{\ell}q_jh_j(z)$.
Starting from zero, we concatenate these intervals in decreasing order of cost, each open on the left and closed on the right. We define $b$ to take value $z$ on the corresponding interval and zero thereafter.

We denote by $V(b)$ the expected total cost per bin. By the above construction,
\begin{equation*}
V(b)=\sum_{j=1}^{\ell}q_j\sum_z zh_j(z)
=\sum_z z\sum_{j=1}^{\ell}q_jh_j(z)
=\int_0^\infty b(y)\,dy,
\end{equation*}
where the summation over $z$ is taken over all distinct positive costs. Hence, $1-V(b)$ is the expected unused capacity per bin.

We now define the analogue of (\ref{eq:finrate}) for a type $(T,p)$. For any $t\ge 0$, let $b(t+)$ denote the right limit of $b$ at $t$.
We use $b(t+)$ instead of $b(t)$ since a sequence of scaled ranks may converge to $t$ from above, in which case the corresponding costs converge to $b(t+)$, which can be strictly smaller than $b(t)$.
For any type $(T,p)$ with $T=(t_1,\ldots,t_k)$, we define
\begin{equation}\label{risk}
 \Risk\left(T,p\right)=\sup_b\left\{
 \sum_{j=1}^k b\left(t_j+\right)+p\cdot\left(1-V(b)\right)\right\},
\end{equation}
where the supremum is taken over all step functions $b$ constructed above.
As we show in Section~\ref{sec:lowerround}, for any type $(T,p)$, restricting the supremum in (\ref{risk}) to distributions supported on at most five bin configurations does not change its value.

Recall that for an agent $i$ chosen uniformly at random from $N$, we have $\mathbb E[N_{T_i}(y)]=\lfloor ny\rfloor/n$ for all $y\in[0,B]$ and $\mathbb E[p_i]=1$.
Since $\lfloor ny\rfloor/n$ converges to $y$ as $n\to\infty$, we define $\beta$ by the following optimization problem over probability distributions $\lambda$ of types.
\begin{equation}\label{value}
\begin{aligned}
\beta=\inf_{\lambda,r}\quad &r\\
\text{subject to}\quad
&\Risk\left(T,p\right) \le r
\quad\text{with probability one over }(T,p)\sim\lambda,\\
&\mathbb E_\lambda[N_T(y)]=y
\qquad \forall y\in [0,B],\\
&\mathbb E_\lambda[p]=1.
\end{aligned}
\end{equation}

To establish the upper bound in Theorem~\ref{main}, we will make use of an optimal distribution of types. The following proposition, proved in Appendix~\ref{app::prop::infimum-attain}, guarantees its existence.

\begin{proposition}\label{prop::infimum-attain}
    The infimum in (\ref{value}) is attained.
\end{proposition}

\subsection{Envelopes and Allocation Sequences}\label{sec:ratestoassignments}

To establish the upper bound in Theorem~\ref{main}, we need to construct an infinite allocation sequence of approximation ratio at most $\beta+O(\log n/n)$ for every sufficiently large $n$.
There are two difficulties in obtaining such a sequence from an optimal solution to (\ref{value}). 
First, a probability distribution over types does not specify how to assign chores to $n$ agents.
Second, each type records only the scaled ranks up to $B$. Even if we determine the assignment of the first $\lfloor Bn\rfloor$ chores, we still need to assign all subsequent chores.

In Section~\ref{sec:extensiontest}, we extended a finite prefix of an allocation sequence by bounding the number of picks of each agent at every subsequent rank. We adopt a similar approach here. 
Given a type $(T,p)$, we first determine how many of the first $k$ chores an agent of this type can receive for every $k\ge 1$, while ensuring that her total cost is at most $\Risk\left(T,p\right)$ for every $c\in\mathcal C$.
% Given a type $(T,p)$, we first show how to bound the number of picks of the corresponding agent at every scaled rank while preserving the guarantee in (\ref{risk}). 
We then establish a sufficient condition under which these bounds allow us to construct an infinite allocation sequence.

Suppose that the $j$-th occurrence of agent $i$ in an allocation sequence is at rank $r_j$. Since $p_i=nx_i$ and $t_j=r_j/n$, her discrepancy at rank $r_j$ is $D_i(r_j)=j-r_jx_i=j-p_it_j$.
Thus, the discrepancy remains unchanged after scaling the ranks and rates.
Given a type $(T,p)$ with $T=(t_1,\ldots,t_k)$, we use the maximum discrepancy attained up to each scaled rank $y$ to bound the number of picks of the agent. Specifically, setting $t_0=0$, we define
\begin{equation*}
S(y)=\max\limits_{0\le j\le k,\,t_j\le y}\{j-pt_j\}
\qquad\text{and}\qquad
F(y)=py+S(y).
\end{equation*}
Suppose that the agent receives $q$ chores with scaled ranks at most $y$. To ensure that her discrepancy does not exceed $S(y)$, we require that $q-py\le S(y)$, or equivalently, $q\le\lfloor F(y)\rfloor$.
For every $j\in[k]$, we have $S(t_j)\ge j-pt_j$ and hence $F(t_j)\ge j$. Moreover, since $t_k\le B$, we have $S(y)=S(B)$ for every $y\ge B$. Thus, $F$ grows linearly at rate $p$ beyond $B$.

In the subsequent analysis, we will need to increase the rate $p$ while keeping $S$ unchanged. We therefore consider a more general class of functions.
We call a function $F:[0,\infty)\to[0,\infty)$ an \emph{envelope} if $F(y)=py+S(y)$, where $p\ge 0$ and $S$ is a nonnegative, nondecreasing, right-continuous step function with finitely many jumps. We refer to $p$ as the rate of $F$.

We next bound $\mathcal R(T,p)$ in terms of the envelope $F$.
In the following, we extend (\ref{risk}) to any finite nondecreasing sequence $T$ of nonnegative scaled ranks, including the empty sequence, and any $p\ge 0$.
Consider an envelope $F(y)=py+S(y)$. Let $\Delta S(s)=S(s)-S(s-)$ denote the size of the jump of $S$ at $s$, where $S(0-)=0$. Suppose that $T=(t_1,\ldots,t_k)$ satisfies $N_T(y)\le\lfloor F(y)\rfloor$ for every $y\ge 0$.

Fix any step function $b$ in (\ref{risk}) and let $d_z=b(z-)-b(z+)$ denote the size of its drop at $z$.
Since $b(t+)=\sum_{z>t}d_z$, each drop at $z$ contributes to the scaled ranks strictly smaller than $z$.
By summation by parts, as in Section~\ref{sec:evaluate}, we have
\begin{equation*}
\begin{aligned}
\sum_{j=1}^k b(t_j+)
\le \sum_z d_zF(z-)=p\sum_z zd_z+\sum_z d_z\sum_{s<z}\Delta S(s)=pV(b)+\sum_s\Delta S(s)b(s+),
\end{aligned}
\end{equation*}
where the inequality follows by taking the left limit of $N_T(y)\le F(y)$ at $z$, and the last equality follows from $V(b)=\sum_z zd_z$ and interchanging the order of summation. Adding $p(1-V(b))$ to both sides and taking the supremum over $b$, we obtain
\begin{equation*}
\Risk\left(T,p\right)\le p+\sup_b\sum_s\Delta S(s)b(s+).
\end{equation*}
We call the right-hand side of the above inequality the \emph{budget} of $F$.
The following lemma shows that the preceding inequality holds with equality when $S$ is the running maximum of the~discrepancy.

% We bound the number of ranks an agent can receive by each time $y$. An \emph{envelope} is a function $F(y)=p\cdot y+S(y)$ with $p\ge0$. We require $S$ to be a nonnegative nondecreasing right-continuous step function with finitely many jumps and $S(0-)=0$. We define its \emph{budget} as
% \begin{equation*}
%  p+\sup_b\sum_s\Delta S(s)\cdot b\left(s+\right),
%  \qquad \Delta S(s)=S(s)-S\left(s-\right).
% \end{equation*}
% The $j$th slot becomes available when $F$ first reaches or exceeds $j$. We write $C_F(y)=\floor*{F(y)}$ for the number of slots available by $y$, and $C_F(y-)$ for the number available strictly before $y$.

% Suppose we assign each rank in $T$ to a distinct slot available by that rank. For a step function $b$ with drops of size $d_z$ at times $z$, we have
% \begin{equation*}
%  \sum_j b\left(t_j+\right)
%  =\sum_z d_z\cdot N_T\left(z-\right)
%  \le\sum_z d_z\cdot F\left(z-\right)
%  =p\cdot V(b)+\sum_s\Delta S(s)\cdot b\left(s+\right).
% \end{equation*}
% Thus $\Risk(T,p)$ is at most the budget.

% For a finite instance, we give each agent an envelope and assign rank $k$ to a slot available \emph{strictly before} $k/n$. Indeed, when a bin is drawn uniformly from an agent's normalized MMS partition, the cost of chore $k$ includes the drop at $k/n$. The agent receives at most $F(k/n-)$ of the first $k$ chores. We can therefore bound her cost by the budget as above. We can assign the ranks greedily if at least $k$ slots in total are available strictly before $k/n$ for every $k$.

\begin{lemma}\label{records}
% For any finite ordered list $T$ of nonnegative ranks and any $p\ge0$, we set $t_0=0$ and
% $S(y)=\max_{j:\,t_j\le y}\left\{j-p\cdot t_j\right\}$.
% This envelope makes slot $j$ available by $t_j$ with budget $\Risk(T,p)$.
Let $T=(t_1,\ldots,t_k)$ be any finite nondecreasing sequence of nonnegative scaled ranks and let $p\ge 0$.
The envelope $F$ constructed above from $(T,p)$ satisfies $N_T(y)\le\lfloor F(y)\rfloor$ for every $y\ge 0$, and its budget is exactly $\Risk\left(T,p\right)$.
\end{lemma}
\begin{proof}
By construction, $F(t_j)\ge j$ for every $j\in[k]$. Since $F$ is nondecreasing, we have $N_T(y)\le\lfloor F(y)\rfloor$ for every $y\ge 0$. Thus, $\Risk\left(T,p\right)$ is at most the budget of $F$. It remains to show the reverse inequality.

We fix any step function $b$ in the definition of the budget of $F$ and show that
\begin{equation*}
\Risk\left(T,p\right) \ge p+\sum_s\Delta S(s)b(s+)
=p+\sum_z d_zS(z-),
\end{equation*}
where the equality follows by interchanging the order of summation.

For each drop at $z$ with $S(z-)>0$, we choose an index $j$ such that $t_j<z$ and $j-pt_j=S(z-)$.
If we move the drop to $u\in(t_j,z)$, then it contributes $d_zN_T(u-)$ to the sum of the right limits at the scaled ranks in $T$ and $ud_z$ to the integral of the resulting step function.
Since $N_T(u-)\geq j$, its net contribution to the quantity inside the supremum in (\ref{risk}) is at least $d_z(j-pu)$.
To make this lower bound arbitrarily close to $d_zS(z-)$, we move the drop to $t_j+\delta$, keeping its size unchanged.
Since there are finitely many drops, we can choose a common $\delta>0$ such that $t_j+\delta<z$ for every such drop.
We delete all drops with $S(z-)=0$. If several drops move to the same position, we combine them by adding their sizes.
We denote the resulting step~function~by~$\widetilde b$.

We first show that $\widetilde b$ can also be induced by a probability distribution over finitely many bin configurations. Since we only move drops to the left or delete them, $\widetilde b(y)\leq b(y)$ for every $y>0$.
We draw a bin configuration from a distribution inducing $b$.
For each positive value $a$ attained by $b$, we partition the interval $I$ on which $b$ takes value $a$ into finitely many subintervals on which $\widetilde b$ is constant.
Independently for each original occurrence of $a$ in the chosen configuration, we choose a subinterval $J$ with probability $|J|/|I|$ and replace $a$ by the value of $\widetilde b$ on $J$, deleting zero costs.
Since the expected multiplicity of $a$ is $|I|$, the expected number of occurrences assigned to $J$ is $|J|$.
Summing over all such subintervals on which $\widetilde b$ takes the same positive value gives its desired expected multiplicity.
Moreover, every bin remains feasible since no cost increases, and only finitely many bin configurations can result.

Since $\widetilde b$ is one of the step functions over which the supremum in (\ref{risk}) is taken, we have
\begin{equation*}
\mathcal R(T,p)
\ge \sum_{\ell=1}^k\widetilde b(t_\ell+)+p(1-V(\widetilde b))\ge p+\sum_{z:S(z-)>0}d_z\bigl(S(z-)-p\delta\bigr).
\end{equation*}
Letting $\delta$ tend to zero gives $\mathcal R(T,p)\ge p+\sum_z d_zS(z-)$. Taking the supremum over $b$ completes the proof.
\end{proof}

We next give a sufficient condition for constructing an infinite picking sequence from $n$ envelopes.
For any envelope $F$, we write $C_F(y)=\lfloor F(y)\rfloor$ and denote by $C_F(y-)$ its left limit at $y>0$.
For each agent $i\in N$, let $F_i$ be an envelope of rate $p_i$ and budget at most $r$.
We claim that we can construct an infinite picking sequence of approximation ratio at most $r$ if
\begin{equation*}
\sum_{i\in N}C_{F_i}\bigl((k/n)-\bigr)\geq k
\qquad \forall k\in \mathbb Z_{>0}.
\end{equation*}
We assign the chores in increasing order of rank. When assigning chore $e_k$, since $\sum_{i\in N}t_i(k-1)=k-1$, there exists an agent $i$ satisfying $t_i(k-1)<C_{F_i}((k/n)-)$. We assign $e_k$ to any such agent.

For any envelope $F$ and integer $j\geq 1$, let $s_j$ be the smallest $y$ such that $F(y)\geq j$, with $s_j=\infty$ if no such $y$ exists.
By monotonicity and right continuity, $C_F(y)$ and $C_F(y-)$ count the indices $j$ with $s_j\leq y$ and $s_j<y$, respectively.
To prove the claim, fix any finite prefix, a cost vector $c\in\mathcal C$ on this prefix and an agent $i$ receiving chores at ranks $k_1<\cdots<k_q$. Since $j-1=t_i(k_j-1)<C_{F_i}((k_j/n)-)$, we have $s_j<k_j/n$ for the envelope $F_i$.
Hence, for the step function $b$ induced by $c$, we have $b(s_j+)\geq b(k_j/n)=c(e_{k_j})$. This inequality may fail if $s_j=k_j/n$, which explains why we use the left limit of $C_{F_i}$.
Since $T=(s_1,\ldots,s_q)$ satisfies $N_T(y)\leq C_{F_i}(y)$ for every $y\geq 0$, by (\ref{risk}), $V(b)\leq 1$ and the bound preceding Lemma~\ref{records}, we have $c(X_i)\leq\sum_{j=1}^q b(s_j+)\leq\mathcal R(T,p_i)\leq r$. This proves the claim.

For a distribution over envelopes, we write $H(y)=\mathbb E[C_F(y)]$ for the average upper bound on the number of picks per agent by scaled rank $y$.
By Proposition \ref{prop::infimum-attain} and Lemma~\ref{records}, an optimal distribution $\lambda$ in (\ref{value}) induces a distribution of envelopes with budgets at most $\beta$ almost surely, mean rate one and $H(y)\geq\mathbb E_\lambda[N_T(y)]=y$ for every $y\in[0,B]$.
Conversely, we show that $\beta\leq r$ if there exists a distribution of envelopes with budgets at most $r<5/3$ almost surely, mean rate at least one and $H(y)\geq y$ for every $y\in[0,B]$.
The main step is to construct a distribution of scaled ranks satisfying $\mathbb E[N_T(y)]=y$ while ensuring that $t_j\geq s_j$.

Consider any such distribution of envelopes. 
Taking a bin containing a single chore of cost one and a bin containing three chores of cost $1/3$ each in the definition of the budget gives $F(1-)\leq r$ and $F(3-)\leq 3r$, respectively.
Since $r<5/3$ and $B<3$, we have $C_F(1-)\leq 1$ and $C_F(B)\leq 4$ almost surely.
By bounded convergence, $H$ is right-continuous on $[0,B]$ and $H(s-)=\mathbb E[C_F(s-)]$ for every $0<s\leq B$.
We set $H(0-)=0$. Since the expected number of indices $j$ with $s_j=s$ is $H(s)-H(s-)$, we assign each such index a scaled rank uniformly distributed over $[H(s-),H(s)]$.
Specifically, we draw $U$ uniformly at random from $[0,1]$, independently of $F$, and set
\begin{equation*}
t_j=H(s_j-)+U\bigl(H(s_j)-H(s_j-)\bigr)
\qquad \forall j\in [C_F(B)].
\end{equation*}
Let $T'$ be the resulting nondecreasing sequence of scaled ranks. Taking left limits in $H(y)\geq y$ gives $t_j\geq H(s_j-)\geq s_j$.

For any $0<y\leq H(B)$, let $s$ be the smallest $x\in[0,B]$ such that $H(x)\geq y$.
By right continuity, $H(s-)\leq y\leq H(s)$. The indices with $s_j<s$ satisfy $t_j\leq H(s_j)<y$ and contribute $H(s-)$ to $\mathbb E[N_{T'}(y)]$.
If $H(s)>H(s-)$, each index with $s_j=s$ satisfies $t_j\leq y$ with probability $(y-H(s-))/(H(s)-H(s-))$.
Thus, these indices contribute $y-H(s-)$ in expectation, which also holds when $H(s)=H(s-)=y$.
Since $s_j>s$ implies $t_j\geq H(s)\geq y$, we have $\mathbb E[N_{T'}(y-)]\leq y\leq\mathbb E[N_{T'}(y)]$.
For any $0\leq y<H(B)$ and $0<\varepsilon\leq H(B)-y$, it follows that
\begin{equation*}
y\leq\mathbb E[N_{T'}(y)]
\leq\mathbb E[N_{T'}((y+\varepsilon)-)]
\leq y+\varepsilon.
\end{equation*}
Letting $\varepsilon$ tend to zero gives $\mathbb E[N_{T'}(y)]=y$, which also holds at $y=H(B)$ since all $C_F(B)$ entries are counted.

We obtain $T$ by discarding all entries of $T'$ larger than $B$.
Since $H(B)\geq B$, we have $\mathbb E[N_T(y)]=y$ for every $y\in[0,B]$.
Taking left limits at one gives $\mathbb E[N_T(1-)]=1$, which together with $N_T(1-)\leq C_F(1-)\leq 1$ implies that $T$ contains exactly one scaled rank below one almost surely.
Since $T$ contains at most four entries and $p\leq r<2$, $(T,p)$ is a type almost surely.
Moreover, $N_T(y)\leq C_F(y)$ for every $y\geq 0$ implies $\mathcal R(T,p)\leq r$.
Finally, since $\mathbb E[p]\geq 1$ and $V(b)\leq 1$, replacing $p$ by $p/\mathbb E[p]$ gives mean rate one without increasing $\mathcal R(T,p)$. Hence, $\beta\leq r$.

For $y>B$, although a mean rate of one ensures that $\mathbb E[F(y)]\geq y$, rounding $F(y)$ down may decrease the bound by almost one per agent.
To compensate for the loss incurred when rounding the distribution to $n$ envelopes in Section~\ref{sec::upperrounding}, we seek a distribution under which $H(y)$ exceeds $y$ by a positive constant for every $y\geq B$.
Our choice of $B$ is motivated by the restriction that the fourth pick imposes on the rate.
For any envelope of budget at most $\beta$, if $F(s)\geq 4$ for some $s<3$, then by the monotonicity of $S$ and the above bound on $F(3-)$, we have $4+p(3-s)\leq F(3-)\leq 3\beta$.
For $4/\beta\leq s<3$, the inequality $4+p(3-s)\leq 3\beta$ already follows from $p\leq\beta$.
The following proposition, proved in Appendix~\ref{app:prop:extension}, gives $4/\beta\approx 2.62$, slightly below our choice of $B=2.65$.

\begin{proposition}\label{extension}
The optimal value $\beta$ of (\ref{value}) satisfies $1.52664<\beta\leq 1.526659$.
Moreover, there exists a probability distribution over envelopes with mean rate at least one such that, with probability one, the budget of $F$ is at most $\beta$ and $S(y)=S(B)\leq 4$ for every $y\geq B$. Under~this~distribution,
\begin{equation*}
H(y)\geq y\qquad \forall y\in [0,B],
\qquad
H(y)\geq y+0.001\qquad \forall y\geq B.
\end{equation*}
% We have $1.5266575<\beta\le1.52665805$. There exists a distribution of envelopes with budgets at most $\beta$, mean rate at least one and $S(y)=S(B)\le4$ for $y\ge B$ such that
% \begin{equation*}
%  H(y)\ge y\qquad \forall y\in [0,B],\qquad H(y)\ge y+0.001\qquad \forall y\ge B.
% \end{equation*}
\end{proposition}

%%%%%%%%%%%%%%%%%%%%%%%%%%%%%%%%%%%%%%%%%%%%%%%%%%%%%%%%%%%%%%%%%%%%%
\subsection{The Lower Bound on $\alpha_n$}\label{sec:lowerround}

To establish the lower bound in Theorem~\ref{main}, we construct a distribution of scaled ranks and rates from an optimal allocation sequence for $n$ agents.
To apply (\ref{eq:finrate}), we need to convert a distribution over bin configurations into a packing into $n$ bins.
As we show below, for any $T$ with at most four entries, it suffices to consider distributions supported on at most five bin configurations in (\ref{risk}).
Since rounding up their multiplicities increases the total by less than five, we reserve four bins for rounding and scale the ranks and rates using $n-4$ instead of $n$.
The following lemma allows us to compensate for the resulting shortfalls in the expectation constraints in (\ref{value}).

\begin{lemma}\label{lem:repair}
Let $0\le\omega\le 1/30$ and let $\lambda$ be a probability distribution over pairs $(T,p)$, where $T$ is a finite nondecreasing sequence of nonnegative scaled ranks and $p\ge0$.
Suppose that $\mathcal R(T,p)\le r$ almost surely, $\mathbb E_\lambda[p]\ge1-\omega$ and $\mathbb E_\lambda[N_T(y)]\ge y-\omega$ for every $y\in[0,B]$. Then $\beta\le\max\{r,1.5\}+33\omega$.
% Suppose a distribution of finite rank lists and nonnegative rates satisfies $\Risk(T,p)\le r$ almost surely, $\E p\ge1-\omega$ and $\E N_T(y)\ge y-\omega$ on $[0,B]$, where $0\le\omega\le1/30$. Then
% $\beta\le\max\left\{r,1.5\right\}+33\cdot\omega$.
\end{lemma}
\begin{proof}
By Proposition~\ref{extension},
we may assume that $\max\{r,1.5\}+33\omega<5/3$. To compensate for the shortfall in the expected number of scaled ranks, we construct an auxiliary distribution of envelopes. We draw $x$ uniformly at random from $[0,1]$ and apply Lemma~\ref{records} with $p=0$ and
\begin{equation*}
T_x=
\begin{cases}
(0,1),&x<0.1,\\
(x,3-2x,3-2x),&x\ge0.1.
\end{cases}
\end{equation*}
Since $C_F(y)=N_{T_x}(y)$, this distribution satisfies $H(y-)\ge y$ for $0<y\le1$ and $H(y-)=1+0.1+2\Pr[x>(3-y)/2]=y+0.1$ for $1<y\le B$.

We claim that every auxiliary envelope has budget at most $1.5$. Fix any $b$ in (\ref{risk}). For any $z>0$, $b(y+)\ge z$ if and only if the expected number of chores of cost at least $z$ per bin exceeds $y$.
For $x<0.1$, the claim follows from $b(0+)\le1$ and $b(1+)\le1/2$.
Otherwise, let $a=b(x+)$ and $z=b((3-2x)+)\le1/2$. If $z\le1/4$, then $a+2z\le1.5$. Otherwise, we show that $a+z\le1$.
Suppose for contradiction that $a+z>1$. A bin containing a chore of cost at least $a$ cannot contain another of cost at least $z$.
Since $a\ge z$, the probability of such a bin exceeds $x$. Each other bin contains at most three chores of cost at least $z$.
Thus, the expected number of such chores per bin is less than $x+3(1-x)=3-2x$, a contradiction. Hence, $a+2z\le1+z\le1.5$.

We apply Lemma~\ref{records} to each $(T,p)$ drawn from $\lambda$ and mix in the auxiliary distribution with probability $30\omega$. Taking left limits gives $H(y-)\ge y-\omega$ for $0<y\le1$ and $H(y-)\ge y+2\omega$ for $1<y\le B$.
We replace the envelopes of the fraction $\omega$ of agents with the largest $s_1$ by the envelope for $T=(0,1)$ and $p=0$, splitting ties as needed. Since $C_F(1-)\le1$ and $C_F(B)\le4$ by Section \ref{sec:ratestoassignments}, the expected count strictly before $y$ becomes $\min\{1,H(y-)+\omega\}\ge y$ for $0<y\le1$ and decreases by at most $2\omega$ for $1<y\le B$.
Hence, $H(y)\ge y$ throughout $[0,B]$. Since each rate is below two, the resulting mean rate is at least $(1-30\omega)(1-\omega)-2\omega\ge1-33\omega$.
We increase each rate by $33\omega$ while keeping $S$ unchanged, which restores the mean rate to at least one and increases each budget by $33\omega$. The converse construction in Section~\ref{sec:ratestoassignments} then gives the desired~bound.
\end{proof}

Since $\beta>1.5$ by Proposition~\ref{extension}, to establish the lower bound in Theorem~\ref{main}, it suffices to verify the conditions of Lemma~\ref{lem:repair} with $r=\alpha_n$ and $\omega=O(1/n)$.

\begin{proof}[Proof of the lower bound in Theorem~\ref{main}]
For sufficiently large $n$, we fix the optimal sequence $a$ and feasible rates $x_1,\ldots,x_n$ from Section~\ref{section::bridge1}.
We set $n'=n-4$ and choose $i$ uniformly at random from $N$. Let $p=n'x_i$ and let $T$ list the scaled ranks $k/n'$ with $a_k=i$ and $k\le Bn'$ in increasing order.
Then $\mathbb E[p]=n'/n$ and $\mathbb E[N_T(y)]=\lfloor n'y\rfloor/n\ge y-(4B+1)/n$ for every $y\in[0,B]$.

We claim that $\mathcal R(T,p)\le\alpha_n$ for every $i$.
Since $Bn'<3n$, Section~\ref{section::bridge1} gives $|T|\le4$. For any such $T$ and any $b$ in (\ref{risk}), we mark the positive values $b(t+)$ for $t\in T$.
We round each cost down to the largest marked value no greater than it, deleting the cost if none exists. This preserves the counts at or above each marked value and hence all $b(t+)$.
Since $V(b)$ cannot increase and $p\ge0$, the objective in (\ref{risk}) cannot decrease.
The vector of expected multiplicities of the marked costs is a convex combination of bin configuration vectors in dimension at most four. By Carathéodory's theorem, at most five configurations suffice.

Fix any $b$ induced by at most five configurations and take $\lceil n'q_j\rceil$ copies of each configuration of probability $q_j$.
The rounding increments sum to an integer below five. Thus, we can pad with empty bins to obtain $n$ bins.
Sorting the costs in nonincreasing order gives a cost vector $c\in\mathcal C$ satisfying $c(M)\le n'V(b)+4$.
For each $t=k/n'\in T$ with $b(t+)>0$, the expected number of chores of cost at least $b(t+)$ per bin exceeds $t$.
Rounding up gives more than $n' t=k$ such chores, so $c(e_k)\ge b(t+)$. Since $T(c)\ge n'(1-V(b))$, (\ref{eq:finrate}) gives
\begin{equation*}
\sum_{t\in T}b(t+)+p(1-V(b))
\le c(X_i)+x_iT(c)\le\alpha_n.
\end{equation*}
Taking the supremum over $b$ proves the claim. Lemma~\ref{lem:repair} now applies with $r=\alpha_n$ and $\omega=(4B+1)/n$, yielding $\alpha_n\ge\beta-O(1/n)$.
\end{proof}

%%%%%%%%%%%%%%%%%%%%%%%%%%%%%%%%%%%%%%%%%%%%%%%%%%%%%%%%

\subsection{The Upper Bound on $\alpha_n$}\label{sec::upperrounding}

To establish the upper bound in Theorem~\ref{main}, we round the distribution in Proposition~\ref{extension} to $n$ envelopes of budget at most $\beta$.
We first ensure that the condition $\sum_{i\in N}C_{F_i}((k/n)-)\ge k$ in Section~\ref{sec:ratestoassignments} holds for every $1\le k\le nY$, where $Y=\Theta(n/\log n)$. Increasing each rate by $5/Y$ then suffices for all larger $k$.

\begin{proof}[Proof of the upper bound in Theorem~\ref{main}]

For a sufficiently large constant $C$, we set $\omega=\lceil C\log n\rceil/n$ and $Y=\lfloor0.001/(100\omega)\rfloor$. We take $n$ sufficiently large that $Y>B$.
To compensate for the rounding loss on $(1,B]$, we mix in the auxiliary distribution from the proof of Lemma~\ref{lem:repair} with probability $30\omega$.
Taking left limits in Proposition~\ref{extension} and using the auxiliary counts, we obtain for the resulting distribution
\begin{equation*}
H(y-)\ge
\begin{cases}
y, & 0<y\le1,\\
y+3\omega, & 1<y\le B,\\
y+0.0005, & B<y\le Y.
\end{cases}
\end{equation*}
For the last range, $(1-30\omega)(y+0.001)\ge y+0.0005$ since $30\omega Y\le0.0003$ and $\omega\to0$.

Almost surely, each budget is at most $\beta$, $p\le\beta<2$ and $S(y)\le4$ for every $y\ge0$.
Hence, $C_F(Y)\le d:=2Y+4$, and $C_F(B)\le4$ by Section~\ref{sec:ratestoassignments}.
For each of the finitely many vectors $(C_F((k/n)-))_{k=1}^{nY}$ of positive probability, we retain one representative envelope satisfying these bounds and give it weight $n$ times that probability.
By bounded convergence, the weighted count strictly before $k/n$ is $n\mathbb E[C_F((k/n)-)]=nH((k/n)-)$.
We set aside the integer part of each weight. The remaining weights sum to an integer $L\le n$. While $L\ge8$, we list the values $s_j$ of the remaining envelopes in nondecreasing order, with multiplicity, separately on $[0,B]$ and $(B,Y]$.
Each entry carries the remaining weight of its envelope. We form consecutive groups, closing each when its weight first reaches or exceeds $16$ in the first list or $8d$ in the second.

For each envelope, we count its entries in each of the at most $4L/16+dL/(8d)$ complete groups.
Applying Carathéodory’s theorem to the average of these vectors with weights normalized by $L$, we preserve the weight of every complete group and the total weight $L$ using at most $1+3L/8\le L/2$ envelopes.
A prefix of either list can lose weight only in its last group. Since each entry initially weighed less than one, the respective losses are at most $17$ and $8d+1$.
We set aside the integer parts of the new weights. Since there are at most $L/2$ such weights, their fractional parts sum to less than $L/2$.
After at most $\log_2 n$ rounds, we distribute the remaining $L<8$ copies arbitrarily among the representatives, incurring additional losses of at most $32$ and $8d$, respectively.
Since the entries strictly before any $y=k/n\le Y$ form a prefix of each list, the respective rounding losses are at most $n\omega$ and $dn\omega$ for sufficiently large $C$.

As in the proof of Lemma~\ref{lem:repair}, we replace the $n\omega$ envelopes with the largest $s_1$ by the envelope for $T=(0,1)$ and $p=0$, breaking ties arbitrarily.
For $y=k/n\le1$, the count $q\ge k-n\omega$ strictly before $y$ becomes $\min\{n,q+n\omega\}\ge k$ since $C_F(1-)\le1$.
For $1<y\le B$, each replacement decreases the count by at most $4-2=2$, bringing the total loss to at most $3n\omega$.
For $B<y\le Y$, each replacement decreases the count by at most $d$.
Including the rounding losses in both lists, the total loss is at most
\begin{equation*}
(1+2d)n\omega\le3dn\omega
\le(0.00006+12\omega)n<0.0005n.
\end{equation*}
Thus, the bounds on $H(y-)$ give the required count for every $k\le nY$.

Let $p_i$ denote the resulting rate of agent $i$. Since $S(Y)\le4$ for each envelope, the count at $Y$ gives $nY\le Y\sum_{i\in N}p_i+4n$.
Increasing each rate by $5/Y$ while keeping $S$ unchanged raises their sum to at least $n+n/Y$ without decreasing any count.
For $y=k/n>Y$, each envelope with updated rate $p$ satisfies $C_F(y-)\ge py-1$, so the total count is at least $(n+n/Y)y-n\ge k$.
Since each budget increases by $5/Y$, the greedy assignment in Section~\ref{sec:ratestoassignments} gives $\alpha_n\le\beta+5/Y=\beta+O(\log n/n)$.
Together with the lower bound in Section~\ref{sec:lowerround}, this proves that $\alpha_n$ converges to $\beta\approx1.527$.
\end{proof}

\section*{Declaration for the Use of AI}
We used OpenAI's ChatGPT to assist with the mathematical analysis, the development and testing of verification programs, and the writing and formatting of the manuscript. We obtained the result for computing the optimal picking sequence in early December 2026. Through a few weeks of intensive discussions with ChatGPT, we derived the approximation ratio analysis, substantially simplified the proof, and improved the exposition. Due to the recent culture of accelerated early posting, we have only been able to carefully polish the proof in the main body of the paper. A better-organized version will be posted soon.

\bibliographystyle{alpha}
\bibliography{mms}

\clearpage
\appendix

\addtocontents{toc}{\protect\setcounter{tocdepth}{1}}

\section{Proving Optimality by Counting Picks}\label{app:examples}

In this appendix, we establish the ratios and repeating blocks reported in Table~\ref{tab:values} for $2\le n\le10$. For each row, we write $R$ for the displayed ratio and $q$ for the block length.
Appendix~\ref{sec:fixedlower} derives the lower bounds by counting picks, and Appendix~\ref{sec:lists} constructs the matching repeating blocks using rank lists.
Appendix~\ref{sec:worked} illustrates both arguments for four agents, and Appendix~\ref{app:verify} summarizes the computational search and verification procedures.

\subsection{Lower Bounds via Pick Counts}\label{sec:fixedlower}\label{app:lower}

Toward a contradiction, we assume that $\alpha_n<R$. On an optimal infinite sequence, Lemma~\ref{lem:freq} gives rates $x_i$ summing to one such that $c(X_i)+x_i\cdot T(c)<R$ for every agent $i$ and every $c\in\mathcal C$. We can evaluate $c(X_i)$ as soon as we know $t_i(s)$ at the ranks $s$ where the cost drops. If $T(c)>0$, this gives $x_i<(R-c(X_i))/T(c)$. We denote by $U_i$ the smallest such bound among the vectors used for $i$, starting with $R/n$ from the empty vector. If $\sum_i U_i\le1$, we reach a contradiction.

Otherwise, the bounds on the other agents give $x_i\ge 1-\sum_{j\ne i}U_j$. If a cost vector $c$ ends at rank $k$ with $c(e_k)>0$ and known counts at all earlier drops, isolating the last drop yields
\begin{equation}\label{eq:countlower}
 c(e_k)\cdot t_i(k)<R-\left(1-\sum_{j\ne i}U_j\right)\cdot T(c)
             -\sum_{s<k}\left(c(e_s)-c(e_{s+1})\right)\cdot t_i(s).
\end{equation}
We take the strongest integer bound for each agent. If the bounds sum to less than $k$, the contradiction follows. If they sum to $k$, all counts are forced, and we can use them in later cost vectors without assigning the intervening ranks. If the sum exceeds $k$, we skip this rank. Once a contradiction is reached, we trace the bounds back and retain only the ranks they used.

Often it suffices to extend an earlier cost vector with equal chores. More generally, we can enumerate packing vertices with drops only at known counts and at $k$. If the scan is inconclusive, we can branch on the next pick as in Section~\ref{sec:vertices}. When $R=\alpha_n$, Theorem~\ref{thm:finite} guarantees that at some finite length every sequence has load at least $R$ on some cost vector.

\paragraph{Lower bounds for $2\le n\le10$.}
We assume that $\alpha_n<R$. In these examples $R\le 3/2$, so the first two rounds must be in opposite orders~\cite{LSV96,FH23}.
Indeed, $n$ unit chores force one pick per agent, and $2\cdot n$ half-unit chores force two.
We label the agents by their first pick.
Then $i$ unit chores followed by $2\cdot(n-i)$ half-unit chores rule out a second pick for agent $i$ through rank $2\cdot n-i$.
The earliest possible second picks are precisely the ranks $n+1,\ldots,2\cdot n$, so agent $i$ receives rank $z_i=2\cdot n+1-i$.

The empty vector, $i$ unit chores and $z_i$ half-unit chores give the bounds
\begin{equation*}
 x_i<U_i:=\min\left\{\frac{R}{n},\frac{R-1}{n-i},\frac{2\cdot(R-1)}{i-1}\right\},
\end{equation*}
where we omit terms with zero denominator.
For each $i$, we choose the longest of these cost vectors attaining the minimum.
We must have $\sum_i U_i>1$.
For $n=2,3$, this sum equals one.

For the remaining examples we start with $t_i(0)=0$, $t_i(i)=1$ and $t_i(z_i)=2$. After we trace back the contradictions, the only ranks needed in~\eqref{eq:countlower} are
\begin{equation*}
\begin{array}{c|ccccccc}
 n & 4 & 5 & 6 & 7 & 8 & 9 & 10\\ \hline
 k & 11,35,69 & 27,106 & 33,162 & 19,33,85 & 59 & 24 & 45,126
\end{array}
\end{equation*}

We extend agent $i$'s chosen cost vector of length $h$ and unused capacity $T$.
For any $h\le t<k$ with $t_i(t)$ known, we append chores of cost $a/D$ through $t$ and $b/D$ through $k$, using the smallest integer denominator allowed by total capacity,
$D=\ceil*{\frac{(t-h)\cdot a+(k-t)\cdot b}{T}}$.
For a single group ($t=h$), we take $a=b=1$.
Otherwise all integers $1\le b<a\le 2\cdot n$ are tried.
If an earlier cost vector leaves space in just one bin, we also try filling that space with equal chores through $k$.
A cost vector is used only if its costs are nonincreasing and a packing exists.

Our verification procedure checks explicit packings and applies~\eqref{eq:countlower}. The integer bounds sum to $k$ at every intermediate rank and to $k-1$ at the final rank, proving $\alpha_n\ge R$.

\subsection{Upper Bounds via Rank Lists}\label{sec:lists}

For each agent $i$, we choose a rate $v_i\ge0$ and a list of positive ranks $t_1\le\cdots\le t_\ell$, possibly empty. For example, $(2,11,11)$ allows one pick by rank $2$ and three by rank $11$. For every $c\in\mathcal C$, we require
\begin{equation}\label{eq:listcost}
 \sum_{s=1}^{\ell}c(e_{t_s})+v_i\cdot T(c)\le R .
\end{equation}
We can discard costs after the last listed rank, since this only increases $T(c)$. Thus, the packing vertices of Section~\ref{sec:vertices} suffice. For the empty list the condition is simply $n\cdot v_i\le R$.

We recall from Section~\ref{sec:counting} that, with $t_0=0$, agent $i$ is allowed at most $\floor*{F_i(k)}$ picks through rank $k$, where
\begin{equation*}
 F_i(k)=k\cdot v_i+\max_{s:\,t_s\le k}\left\{s-t_s\cdot v_i\right\}.
\end{equation*}

\begin{proposition}\label{prop:fixedcounts}
For every $n$, we have $\alpha_n\le R$ if and only if for some positive integer $q$ there are lists of ranks in $[q]$ and rates satisfying~\eqref{eq:listcost} with
\begin{equation*}
 \sum_i\floor*{F_i(k)}\ge k\qquad \forall k\in [q],\qquad
 \sum_i\floor*{q\cdot v_i}\ge q .
\end{equation*}
\end{proposition}
\begin{proof}
We first assume that the conditions hold. At rank $k\le q$, we choose any agent with $t_i(k-1)<\floor*{F_i(k)}$. Such an agent exists since only $k-1$ ranks have been assigned. The bounds are nondecreasing, so $t_i(k)\le F_i(k)$ for every agent.

To see why the rates remain feasible, we fix agent $i$ and a drop at rank $k$. For an index $s$ attaining the maximum in the definition of $F_i(k)$, we have
$t_i(k)-k\cdot v_i\le s-t_s\cdot v_i$.
We move the drop back to $t_s$, deleting it if $s=0$. This only decreases costs, and the moved drop now charges at least $s$ entries of the list. After this shift is repeated for every drop, \eqref{eq:listcost} for the new cost vector implies~\eqref{eq:finrate} for the original one.

For a block of length $q$, we give agent $i$ a quota of $\floor*{q\cdot v_i}$ picks and decrease her rate to $\floor*{q\cdot v_i}/q$. The rates remain feasible and sum to at least one by the second inequality in the proposition. They have common denominator $q$. Since the prefix already has length $q$, Lemma~\ref{lem:completion} yields a repeating block of length $q$.

Conversely, we take the optimal sequence of Theorem~\ref{thm:finite} at ratio $\alpha_n\le R$, denote by $q$ the length of its repeating block, and write $v_i$ for the fraction of that block assigned to $i$. These are the limiting frequencies, so Lemma~\ref{lem:freq} gives feasibility and the quotas sum to $q$. For every agent $i$, her actual picks among the first $q$ ranks form a list satisfying~\eqref{eq:listcost}, and the choice $s=t_i(k)$ in the definition of $F_i(k)$ gives $F_i(k)\ge t_i(k)$, proving the first inequality.
\end{proof}

To repeat the first $q$ ranks themselves, we impose the quotas as we fill the block, requiring
\begin{equation*}
 \sum_i\floor*{\min\{F_i(k),q\cdot v_i\}}\ge k\qquad \forall k\in [q].
\end{equation*}
With these bounds the greedy rule gives each agent at most $q\cdot v_i$ picks. The repeated block therefore satisfies $t_i(k)-k\cdot v_i\le t_i(k-q)-(k-q)\cdot v_i$ for $k>q$. By Lemma~\ref{lem:moving-drops}, we can move each later drop back by $q$ ranks until it lies in the first block.

To choose the rank lists, we start from a cost vector used in the lower bound. At each drop, we enter its rank as many times as the count has increased since the previous drop, which preserves the load on that vector. We then compute the rate limit by~\eqref{eq:listcost} and discard lists that fail at rate zero.
If the integer bounds first fall short at $k$, we try each agent for the missing picks. To allow $s$ picks by $k$, we move any of her first $s$ entries beyond $k$ back to $k$, adding copies of $k$ if needed. We prefer the smallest decrease in rate and recheck all counts, since a lower rate may create an earlier shortage.

\paragraph{Matching constructions.}
By default we take $v_i=U_i$. The empty vector gives an empty list and $n\cdot U_i=R$. Otherwise the cost vector consists of $h$ chores of cost $1/j$, where $j=1$ or $2$, and we use $j$ copies of rank $h$. Since $c(e_h)\le1/j$ and $n\cdot U_i\le R=1+(n-h/j)\cdot U_i$, we have $j-h\cdot U_i\ge0$ and
$j\cdot c(e_h)+U_i\cdot T(c)\le n\cdot U_i+(j-h\cdot U_i)\cdot c(e_h)\le R$.
We give the seven exceptions below, writing $t^{[b]}$ for $b$ copies of rank $t$.
The last column gives costs making~\eqref{eq:listcost} tight, with drops only at the listed ranks.
\begin{equation*}
\begin{array}{c@{\qquad}c@{\qquad}l@{\qquad}l}
 (n,i)&v_i&\text{List of ranks}&\text{Costs at distinct ranks}\\ \hline
 (4,2)&7/34&(2,11,11)&(1,1/5)\\
 (5,1)&1/10&(1,10,19,27)&(1,6/35,1/7,1/7)\\
 (6,1)&10/129&(1,12,33,33)&(1,5/28,1/7)\\
 (7,7)&2/13&(8,8,33^{[4]})&(1/2,1/9)\\
 (8,1)&1/15&(1,59^{[4]})&(1,1/9)\\
 (10,4)&1/13&(4,126^{[10]})&(1,1/21)\\
 (10,10)&16/147&(11,11,66^{[6]})&(1/2,1/13)
\end{array}
\end{equation*}

For five agents the default lists fall short at $27$. When agent $1$ receives the list $(1,27,27,27)$, the cost vector of one unit and $26$ chores of cost $1/7$ limits her rate to $11/100$. At ranks $10$ and $19$ the other agents allow only $8$ and $16$ picks. Since $1+9\cdot11/100<2$, we move her second entry to $10$. The cost vector in the second row now limits her rate to $1/10$. Since $2+9/10<3$, we move her third entry to $19$.

For all seven rows we check~\eqref{eq:listcost} by Section~\ref{sec:vertices}. We move each drop to the last listed rank at or before it, deleting it if there is none. This preserves listed costs and can only increase $T(c)$. Hence, any violation occurs at a packing vertex with drops only at the distinct listed ranks, leaving at most four variables.

Our verification procedure enumerates the possible tight bin equations $\sum_t P_j(t)\cdot d_t=1$. We need only consider nonnegative drops with total cost at most $n$, $c(e_t)\le 1/\ceil*{t/n}$ and left-hand side of~\eqref{eq:listcost} at least $R$. The bound on $c(e_t)$ holds since some bin contains at least $\ceil*{t/n}$ of the first $t$ chores. When we check the minimum and maximum bin load on this region, $2,16,5,2,2,2,2$ possible equations remain in table order.

Together with $d_t=0$, these equations include all that can define a violating vertex. We solve each independent system of as many equations as variables, even allowing equations from different packings. Only one solution per row lies in the region, and the corresponding costs in the last column give equality in~\eqref{eq:listcost}.

Finally, for the chosen lists and rates, we find the first $q$ satisfying the condition for repeating the first block in Appendix~\ref{sec:lists}, then assign each rank to the first available agent.

\subsection{A Worked Example for Four Agents}
\label{sec:worked}

We show how the lower bound for four agents leads to a block of length $34$.

We take $R=49/34$ and suppose for contradiction that a smaller ratio is possible. Four unit chores force each agent to take one of the first four ranks, and eight half-unit chores force each agent to take two of the first eight. Agents are labeled by their first pick. A cost vector of $i$ units followed by $2\cdot(4-i)$ halves rules out a second pick for agent $i$ through rank $8-i$, since $R\le3/2$. Thus, the first eight ranks are $1,2,3,4,4,3,2,1$.

One unit, two units, the empty vector and five halves give the respective bounds
\begin{equation*}
 (U_1,U_2,U_3,U_4)=\left(\frac5{34},\frac{15}{68},\frac{49}{136},\frac5{17}\right).
\end{equation*}
After scanning ranks as in Appendix~\ref{sec:fixedlower}, just three ranks are needed for the contradiction. Every entry in the table below gives the cost of the equal chores appended through $k$ to the initial cost vector. For agent $2$ the last two rows extend her vector at $11$, and for agent $1$ the last row extends her vector at $35$. A first-fit placement of each chore into the bins works for all twelve vectors.
\begin{equation*}
\begin{array}{c|cccc|c}
 k & \text{Agent 1} & \text{Agent 2} & \text{Agent 3} & \text{Agent 4} & \text{Upper bounds on the counts}\\ \hline
 11 & 1/4 & 1/5 & 1/3 & 1/4 &(2,3,3,3)\\
 35 & 1/12 & 1/120 & 1/9 & 1/20 &(6,7,12,10)\\
 69 & 1/204 & 1/290 & 1/18 & 1/43 &(10,14,24,20)
\end{array}
\end{equation*}
For example, agent $2$ has $x_2\ge1-U_1-U_3-U_4=27/136$. Her cost vector at $11$ leaves $1/5$ unused, so~\eqref{eq:countlower} gives $1+(t_2(11)-1)/5+(27/136)/5<49/34$ and hence, $t_2(11)\le3$. The four bounds sum to $11$, so she takes precisely three picks. When the remaining $1/5$ in one bin is filled with $24$ chores of cost $1/120$, we obtain
$1+2/5+(t_2(35)-3)/120<49/34$, so $t_2(35)\le7$.
The bounds at $35$ again sum to $35$. In particular, agent $1$ has six picks. A further five picks by rank $69$ would cost her $1+5/12+5/204=49/34$, which explains the target ratio. The last row allows only $68$ picks in total. This proves $\alpha_4\ge49/34$.

The initial cost vectors suggest lists $(1)$, $(2)$, the empty list and $(5,5)$ with rates $U_i$. At rank $11$ their integer bounds are $(2,2,3,3)$. The lower bound suggests allowing agent $2$ a third pick there. Her cost vector gives the list $(2,11,11)$ and the rate
$v_2=\frac{49/34-7/5}{1/5}=\frac7{34}$.
To check~\eqref{eq:listcost} for this list, we use $T(c)\le4-2\cdot c(e_2)-9\cdot c(e_{11})$, so the condition reduces to $20\cdot c(e_2)+5\cdot c(e_{11})\le21$. Otherwise $c(e_{11})>1/5$ and $c(e_2)+c(e_{11})>1$. The two largest chores then sit alone in separate bins among the first eleven, so the other two bins hold only eight more chores, a contradiction.

For agents $1$ and $4$, we use $T(c)\le 4-h\cdot c(e_h)$ with $h=1,5$ and $c(e_1)\le 1$, $c(e_5)\le 1/2$, respectively. Agent $3$ has an empty list. With the revised rates the first $q$ for which the quotas sum to at least $q$ is $34$, with quotas $(5,7,12,10)$. We check the condition for repeating the first block for $1\le k\le34$. If we choose the first available agent at each rank, we obtain
\begin{center}
\texttt{1234432134\quad 2343123443\quad 2134324314\quad 2343}
\end{center}
Agent $2$ actually picks at $2,7,11$ through rank $11$. This repeated block yields the matching upper bound.

\subsection{Computation and Verification}\label{app:verify}

\paragraph{Computing a sequence.}
We compute optimal sequences using the search procedure of Algorithm~\ref{alg:optimal}.
For the examples in Table~\ref{tab:values}, we read off the repeating block and form either the allocation sequence or its reverse, the picking sequence.
To obtain the picking order for $m$ chores, we repeat the block as needed, take the first $m$ entries, and reverse them.
This guarantees $\alpha_n$ for every $m$.

\paragraph{Finding examples.}
Given $n$ alone, our search procedure tries ratios in $[1,3/2]$ by bisection, checking for a contradiction through rank $200$ using the cost vectors of Appendix~\ref{app:lower}. On success, we raise the trial ratio, and otherwise we lower the ratio. After $21$ steps, we round the midpoint to the nearest fraction with denominator at most $1{,}000$, then try the list changes of Appendix~\ref{sec:lists} with rates estimated from the same cost vectors and blocks of length up to $1{,}000$. This search can be inconclusive. We accept a ratio only after verifying both bounds in rational~arithmetic.

\paragraph{Verification.}
All numerical claims are verified programmatically in rational arithmetic.
For Appendix~\ref{app:examples}, we verify the count bounds, construct all nine repeating blocks, and confirm that the worked examples match the ratios and block lengths reported in Table~\ref{tab:values}.
For Appendix~\ref{ext}, we verify all numerical inequalities in the proof of Proposition~\ref{extension}.
To bound $\log x$ in rational arithmetic, we set $z=(x-1)/(x+1)$ and verify that
\begin{equation*}
 \left|\log x-2\cdot\sum_{j=0}^{59}\frac{z^{2\cdot j+1}}{2\cdot j+1}\right|
 \le \frac{2\cdot|z|^{121}}{121\cdot(1-z^2)}<10^{-30}.
\end{equation*}

\section{The Limiting Ratio and the Extension Property}\label{ext}

\subsection{Proof of Proposition~\ref{prop::infimum-attain}}\label{app::prop::infimum-attain}
We first show that (\ref{value}) admits a feasible solution. We draw $t_1$ uniformly at random from $[0,1]$, let $T$ consist of all scaled ranks $t_1+j\le B$ for integers $j\ge 0$, and set $p=1$. For any $y\in[0,B]$, we have
\begin{equation*}
N_T(y)=\lfloor y\rfloor+
\mathbf 1\{t_1\le y-\lfloor y\rfloor\}.
\end{equation*}
Hence, $\mathbb E[N_T(y)]=y$. Moreover, since $B<3$, each $T$ contains at most three scaled ranks. Since $b(t+)\le 1$ for every $t\ge 0$ and $V(b)\ge 0$, we have $\mathcal R(T,p)\le 4$. Thus, the resulting distribution is feasible for $r=4$.

Let $(\lambda_m,r_m)_{m\ge 1}$ be a sequence of feasible solutions to (\ref{value}) such that $r_m\to\beta$ as $m\to\infty$. For each $k\in[4]$, by Definition \ref{def::type}, the set of types with exactly $k$ scaled ranks is a closed and bounded subset of $\mathbb R^{k+1}$ and hence is compact. Consequently, the space of types, viewed as the disjoint union of these four compact sets, is compact. By Prokhorov's theorem, $(\lambda_m)_{m\ge 1}$ admits a weakly convergent subsequence. Without loss of generality, suppose that $\lambda_m$ converges weakly to $\lambda$. It remains to show that $(\lambda,\beta)$ satisfies all three constraints in (\ref{value}).

We first verify the two expectation constraints. Since $p$ is a bounded continuous function of the type, weak convergence implies that
$\mathbb E_\lambda[p]=\lim_{m\to\infty}\mathbb E_{\lambda_m}[p]=1$.
We next show that $\mathbb E_\lambda[N_T(y)]=y$ for every $y\in[0,B]$. The difficulty is that $N_T(y)$ is not continuous in the scaled ranks, so we cannot directly apply weak convergence. To overcome this difficulty, for any $0\le u<v\le B$, we define a continuous function $f:[0,B]\to[0,1]$ by setting
\begin{equation*}
f(t)=
\begin{cases}
1, & 0\le t\le u, \tabularnewline[2pt]
\dfrac{v-t}{v-u}, & u<t<v, \tabularnewline[6pt]
0, & v\le t\le B.
\end{cases}
\end{equation*}
Observe that for any type $(T,p)$ with $T=(t_1,\ldots,t_k)$, we have
$N_T(u)\le \sum_{j=1}^k f(t_j)\le N_T(v)$.
Since $(\lambda_m,r_m)$ is feasible for every $m\ge 1$, taking expectations gives
$u\le \mathbb E_{\lambda_m}\left[\sum_{j=1}^k f(t_j)\right]\le v$.
As $\sum_{j=1}^k f(t_j)$ is a bounded continuous function of the type, letting $m\to\infty$ gives
\begin{equation*}
\mathbb E_\lambda[N_T(u)]
\le \mathbb E_\lambda\left[\sum_{j=1}^k f(t_j)\right]
\le v
\quad\text{and}\quad
\mathbb E_\lambda[N_T(v)]
\ge \mathbb E_\lambda\left[\sum_{j=1}^k f(t_j)\right]
\ge u.
\end{equation*}
Letting $v$ decrease to $u$ in the first inequality gives $\mathbb E_\lambda[N_T(u)]\le u$ for every $u\in[0,B)$. Similarly, letting $u$ increase to $v$ in the second inequality gives $\mathbb E_\lambda[N_T(v)]\ge v$ for every $v\in(0,B]$. Finally, since $N_T(B)=k$ is continuous in the type, we have $\mathbb E_\lambda[N_T(B)]=B$. Together with the nonnegativity of $N_T(0)$, this proves the claim.

It remains to show that $\mathcal R(T,p)\le\beta$ with probability one over $(T,p)\sim\lambda$. To this end, we first show that for any $r\ge 0$, the set of types satisfying $\mathcal R(T,p)\le r$ is closed.

Fix any step function $b$ considered in (4.1). Since $b$ is nonincreasing and $b(t+)$ takes the smaller value at each discontinuity, the function $t\mapsto b(t+)$ is lower semicontinuous. Hence,~the~set
\begin{equation*}
\left\{(T,p):
\sum_{j=1}^k b(t_j+)+p(1-V(b))\le r
\right\}
\end{equation*}
is closed. By (\ref{risk}), the set of types satisfying $\mathcal R(T,p)\le r$ is the intersection of the above closed sets over all admissible step functions $b$ and is therefore closed.

For any $\varepsilon>0$, since $r_m\to\beta$, we have $r_m\le\beta+\varepsilon$ for all sufficiently large $m$. By feasibility of $(\lambda_m,r_m)$, we have
\begin{equation*}
\Pr_{(T,p)\sim\lambda_m}
\left[\mathcal R(T,p)\le\beta+\varepsilon\right]=1
\end{equation*}
for all sufficiently large $m$. Since the corresponding set of types is closed, by the \mbox{Portmanteau theorem},
\begin{equation*}
\begin{aligned}
\Pr_{(T,p)\sim\lambda}
\left[\mathcal R(T,p)\le\beta+\varepsilon\right]
\ge
\limsup_{m\to\infty}
\Pr_{(T,p)\sim\lambda_m}
\left[\mathcal R(T,p)\le\beta+\varepsilon\right]=1.
\end{aligned}
\end{equation*}
Letting $\varepsilon$ decrease to zero gives $\mathcal R(T,p)\le\beta$ with probability one under $\lambda$. Thus, $(\lambda,\beta)$ is feasible for (\ref{value}), proving that the infimum is attained.

\subsection{Proof of Proposition~\ref{extension}}\label{app:prop:extension}
We prove Proposition~\ref{extension} by estimating the rate lost in supplying extra slots.

\paragraph{The shortage.}
Let $\rho=1.52664$ and $R\in\{\rho,1.526659\}$. Write $A=R-1$, $E=2R-3$, $c=1/R$, $d=2-2c$ and $h=d-c$. Consider a distribution in~\eqref{value} of risk at most $R$. We extend cost intervals slightly when feasible and take limits in~\eqref{risk}. Each fixed time has zero rank mass.

Empty bins give $p\le R$. For $j=1,2$, record a parameter $(j,t)$ for each rank $j-t\in(j-1,jc)$. Costs $1/j$ through that rank give $1+pt/j\le R$, hence $p\le P_j(t)=jA/t$. Family $j$ has unit density on $[\ell_j,1]$, where $\ell_j=jA/R$. Thus the number $m$ of parameters has mean $1-h$. Subtract each improvement $R-P_j$ to define the reference rate
\begin{equation*}
 M=R-\sum_{(j,t)}(R-P_j(t)),\qquad G=\E M=hR+\sum_{j=1}^2 jA\log(1/\ell_j).
\end{equation*}
For first rank $x$, the line of slope $A/(1-x)$ through $(x,1)$ reaches three at $Y_3=x+2(1-x)/A$. Counting two slots and this possible third gives mean shortage
$y-2-\Pr[Y_3\le y]=\sigma(y-a)$ on $[a,v]$ since $x$ is uniform. Here $\sigma=1-A/(2-A)$, $a=1+1/\sigma$ and $v=4/R$. Set missing ranks to $\infty$. As $N_T(y)\le 2+\ind_{\{Y_3\le y\}}+J(y)$, the extra ranks satisfy
\begin{equation*}
 J(y)=\ind_{\{t_3\le y<Y_3\}}+\ind_{\{t_4\le y\}},\qquad \E J(y)\ge\sigma(y-a).
\end{equation*}
A fourth rank by $y$ forces $R-p\ge K(y)=R-(3R-4)/(3-y)$ by costs $1/3$ through $y$. Weight all extra ranks by $-K'$ and put $C=\int_a^v J(y)(-K'(y))\,dy$. Since $K(v)=0$, integration by parts gives $\E C\ge I:=\sigma\int_a^v K(y)\,dy$.

\paragraph{Filling the shortage.}
For $\rho\le r\le R$ define $F_j^r(t,y)=py+j(r-p)\ind_{\{y\ge j-1\}}$ with $p=j(r-1)/t\le r$. At the larger $R$ use one $F_j^R$ per parameter, leaving mass $h$ free. To free another $g=\sigma(v-a)-h\in(0,.007)$, combine the parameters for ranks $x$ and $1+x$ for each $x\in[0,g]$. Use $p=E/(1-2x)$ and jumps $1-px$ at $x$ and $2(A-p(1-x))$ at one, giving $F(y)=2+p(y-1-x)$ after one. Give the free mass fourth slots at density $\sigma$ on $[a,v]$. For a slot at $s$ use $p=R-K(s)$ and jump $3(R-p)$ at two. Then $F(s)=4$. All jumps are nonnegative and $b((j-1)+)\le1/j$ for $j=1,2,3$ bounds the budgets by $R$. Each pair frees one type, giving
\begin{equation*}
 \E p=G-I+\int_0^g\left(R+\frac E{1-2x}-\frac{3A}{1-x}\right)dx>1.0000009 .
\end{equation*}
Assign first ranks $x<c$ to family one, $c+t-d\ge t/(2A)$ to unpaired members of family two and $[1-h-g,1]$ to free types, whose first slots arrive before $.8$. Second slots at $2-t$ cover $[1,2c]$. Unpaired members of family one continue from $2c$ at $x+(1-x)/A$ with density $A/(1-A)>1$ until $g+(1-g)/A\in(1.8,1.9)$. Free types have two by $1.8$. Thus $H(y)\ge y$ through two. Outside family one, $F(2)\ge2R>3$. Pairs have $Y_3>v$. Thus all predicted thirds through $v$ are supplied, and free fourths fill the shortage. From $v$ to $B$ unpaired members of family two supply fourths at $2+(1/A-1)t$ with density $A/(1-A)>1$. This proves $\beta\le R$.

\paragraph{The cost of extra ranks.}
Return to either $R$. We show $e=M-p-C\ge0$. For $m=0$, $x\ge c$ excludes an extra third and a fourth by $s=\max\{a,t_4\}\le v$ gives $R-p\ge K(s)=C$. Two ranks in family two ending at $2-t$ give $p\le E/t$ by halves, hence $M-p\ge 2A-R+1/t\ge A$. Three would cost two. For a mixed pair at $x<c$ and $2-t$, units through $x$ followed by halves through $2-t$ are feasible since $t>x$. They exclude any further parameter and give $p\le E/(t-x)$.

An extra third requires $Y_3>a$, so $x<3-a<.445$. Here units followed by quarters exclude a fourth since $4-3x>B$ and $7/4>R$. On a mixed pair a third by $v$ requires $18(t-x)\le v-2+t$, since otherwise appending costs $1/36$ after the halves charges $3/2+1/36>R$. Thus $17(t-x)\le v-2+x$, giving $t-x<.076$ and $x>d-.076>.445$. Thus $J$ marks at most one interval in $[a,v]$ and $C\le K(a)<.221$, so $e>.30$ for two ranks in family two.

With one parameter or a mixed pair the costs through $s_0=j-t$ leave budget $D$ and capacity $Df$, so $p\le1/f$. Here $(D,f)=(A,t/(jA))$ or $(E/2,(t-x)/E)$ respectively. For rank $k>j$ by $s$ append costs $1/b$ through $s$, taking $b=2(k-j)$ or $76$ respectively. Each bin's remaining capacity is divisible by $1/b$, so we can mix full and empty extensions. The added cost is at least $(k-j)/b$, so
\begin{equation*}
 p(bDf-(s-s_0))\le bD-(k-j)=:\eta,
\end{equation*}
also valid when the bracket is nonpositive since $\eta\ge0$ for the ranks used below.

For an extra rank $k$ put $s=\max\{a,t_k\}$ and $Y=s_0+(k-j)f$. For one parameter $Y=j+(k-jR)f$. For a mixed pair $k=4$ and $Y-v=2(f-c)-(t-d)\ge(2-E)(f-c)$ since $E(f-c)=c-x+t-d$. Thus $Y=Y_3$ for thirds and $Y\ge v$ for fourths. Write $V=\min\{Y,v\}-s$ for the duration of the extra rank and put $Z=\max\{2.2,(k-1)f\}$. The quarter bound gives $x>.44$ for fourths in family one, and $17(t-x)\le v-2+c$ gives $f<1.43$ on mixed pairs with a fourth by $v$. Thus $Z\le4.4$. The lower bounds on $Y$ reach $v$ by $(k-1)f=2.2$ with slope at least $.30$ in $(k-1)f$. Hence $Y-s\ge V+.30(Z-2.2)\ge LV$ where $L=1+4(Z-2.2)$ since $V<.065$. The bracket equals $\eta f+Y-s$ and $\eta\le.054(k-1)$, so
\begin{equation*}
 \frac{1/f-p}{k-1}\ge\frac{LV}{Z(.054Z+LV)}
 \ge\frac{1.02V}{.379+V}\ge\frac23 K(v-V)\ge\frac23 C .
\end{equation*}
The second bound follows from $L(.379-.065(1.02Z-1))\ge.05508 Z^2$. The difference is concave and positive at $2.2,4.4$. Also $K(v-V)=RV/(3-v+V)$ bounds $C$ since $-K'$ increases.

Fix $q=.016$. For a mixed pair put $\Delta=M-E/(t-x)$. Then
$\Delta\ge\min\{q,1-t\}$ for $x\le.05$ and $\Delta\ge\min\{q,38(t-d)\}$ otherwise.
Indeed $\Delta$ is minimized at an end of each interval in either variable, as $(t-x)/(1-x)$ decreases in $x$ and $(t-x)/t$ increases in $t$, so both derivatives can only change sign from $+$ to $-$. At $x=0,.05,c$ the values are $(1-t)/t$, at least $q$ (check $t=d,1$), and $(t-d)/(t(t-c))$, respectively. For the last, $t(t-c)<1/38$ up to $d+q/38$ and we check both ends thereafter.

Since $k\ge3$, we obtain $M-p\ge4C/3$ for $m>0$, plus $\Delta$ for mixed pairs. Hence $e\ge0$, $e\ge\Delta$ on mixed pairs and $M-p\le4e$ for $m>0$. At $\rho$, $\E e\le G-1-I<0$ is impossible. Hence $1.52664<\beta\le1.526659$. At the larger $R$, $\E e<.0000281$.

\paragraph{Extending an optimizer.}
Apply Lemma~\ref{records} to an optimizer at $r=\beta$. To control rounding later, we replace some envelopes by $F_j^r$, retaining the original $e$. In $F_j^r$ slot $i\ge j$ arrives at $j+(i-jr)t/(j(r-1))$ and for $j=2$ the first arrives at $t/(2(r-1))$. These times are nonincreasing in $r$. Replace exactly when $m=1$, $e<q$ and its count never falls below $N_T(y)$ anywhere on
$[0,.696]\cup[1,1.332]\cup[2.54,B]$.
This preserves coverage there. The parameter bounds at $r$ ensure rates never decrease. Budgets stay within $r$ and $S(y)=S(B)\le4$ for $y\ge B$.

We check both gaps and $[B,3.5]$, omitting $[.95,1]$ since all replacements then supply one slot and the others cover their ranks. Since $\E e$ is small we bound $\lfloor F(y)\rfloor+\lambda e$ from below with $\lambda=s/q$ and $s=1$ before $1.49$, $4$ thereafter.

For each parameter start its count $Q_j(t,y)$ at $\lfloor F_j^\rho(t,y)\rfloor$. For $j=2$ and $t>.984$ cap this at two before $2.35$ to handle mixed pairs. Take the infimum over this count and the following alternatives for rejected replacements.

For $m=1$ and $0\le e\le q$ put $p_0=P_j-4e\le p$. The appended costs give $t_k\ge L_k:=j-t+(k-j)(2t/j-E/p_0)$ for $k>j$. For $k=1<j$ units and halves give $t_1\ge L_1:=t-E/p_0$. If at $e=q$ we have $L_4>v$ and $(j=2$ or $t<.555$ or $L_3>v)$, neither rank is extra, so $C=0$ and we recompute with $p_0=P_j-e$.
Rejection on one of the three intervals $[l,u]$ requires some $k\ne j$ with $L_k\le u$ and $F_j^\rho(t,l)<k$. For every such possibility include
\begin{equation*}
 \lambda e+\left\lfloor p_0 y+
 \max\{0,j-p_0(j-t),k-p_0u\}\right\rfloor ,
\end{equation*}
using the second term only from $j-t$ and the third only from $u$. This follows from Lemma~\ref{records} since $t_k\le u$ and $p\ge p_0$. Thus for $m=1$ and $e<q$, whether we replace or keep the envelope,
$Q_j(t,y)\le\lfloor F(y)\rfloor+\lambda e$.

Compare $\sum Q_j+(1-m)f(y)$ with the actual count, where $f$ counts one slot at each of $.8,1.8,2.35,B$. For $m=0$ and $e<q$, $p\ge R-K(a)-q$ supplies the first three. Without a fourth rank by $v$, $p\ge R-q$ supplies four by $B$. Before allowing $\lambda e$, the deficit is at most $s$ with one exception. Indeed each parameter counts at most two before $1.49$, three through $2.54$ and five throughout, while $x<c$ supplies one slot and $2-t$ arrives before $1.332$. Two parameters in family two may lose two before one, but have $e>.30$. Thus $\lambda e$ suffices whenever $e\ge q$.

Consider mixed pairs with $e<q$. If $x\le.05$, then $1-x\ge.95$ and $t>.984$ by the bound on $\Delta$. The first counts at most two, at most one before $1.8$. The second counts none before $.8$, at most three through $2.54$ and four throughout. Hence $\sum Q_j-f\le1$ before $.95$ and $\le2$ from $1.332$ on. If $x>.05$, then $e\ge38(t-d)$. By unit density the uncovered deficit integrates to at most $\int_d^1 s(1-38(t-d)/q)^+dt=sq/76$.

Averaging and subtracting the allowance gives
\begin{equation*}
 H(y)-y\ge hf(y)+\sum_j\int_{\ell_j}^1 Q_j(t,y)\,dt-\lambda\E e-sq/76-y.
\end{equation*}
On a grid of step $10^{-5}$ in $y,t$ and $q/32$ in $e$, this exceeds $.00005$ in the gaps and $.003$ on $[B,3.5]$. Discard partial $t$ cells as $Q_j\ge0$. Use the lower $e$ for $\lambda e$, upper $t,e$ for $p_0$, lower $t$ for $j-t$ and $L_k$ (nondecreasing in $t$ at fixed $p_0$). Take the latest reference slot times and retain all possible rejections. The minimum reaches each multiple of $1/32$ at the latest time among the alternatives. Between grid times $H$ cannot decrease, so we lose at most $10^{-5}$.
\paragraph{Later times.}
For $y\ge3.5$ we have $H(y)-y\ge\E S(B)-\E\{F(y)\}$ since the mean rate is at least one. Braces denote fractional parts. When $m=1$ the rank $j-t$ gives intercept at least $j(R-P_j)$ since the new rate is at most $P_j$. For $m=2$ let $z=2-t$ be the later parameter rank and $b\le1$ the improvement from its partner in family $j$. Then
$S(B)\ge j+1-pz\ge2(R-P_2(t))+jb$ since $p\le P_2(t)-b$, $z\ge1$ and $2-P_2(t)z=2(R-P_2(t))$.
For $m=0$ a fourth by $v$ contributes at least $3C$ since $4-ps\ge3K(s)$ at $s=\max\{a,t_4\}$. As $C\le3e$ when $m>0$, we conclude
\begin{equation*}
 \E S(B)\ge\sum_j\int_{\ell_j}^1 j(R-P_j)\,dt+3(I-3\E e)>.618.
\end{equation*}

The same grid checks exclude rejection on $\mathcal J$, consisting of $[.37,.55],[.591,1]$ in family one and $[.734,1]$ in family two. Of this mass $.855$, at most
$270\E e+\int_d^1(2-270\min\{1-t,38(t-d)\})^+\,dt<.0152$
is missing from replacements. Indeed $270e$ covers two parameters for $e\ge q$ and the integral covers the excess on mixed pairs. Bounding the fractional part elsewhere by one gives
\begin{equation*}
 \E\{F(y)\}\le.1602+\sum_{(j,l,U)\in\mathcal J}\int_l^U\{F_j^r(t,y)\}\,dt<.617.
\end{equation*}
Up to $17$ bound the fractional part by $F_j^R-\floor*{F_j^\rho}$. Each slot $i>j\rho$ counts on $t\le j(\rho-1)(y-j)/(i-j\rho)$. Its mass is concave once this threshold reaches $l$. Thus the bound is convex between entry times. Check these and both ends (52 points).
Thereafter $z=F_j^r(t,y)$ has decreasing density $t^2/(j(r-1)(y-j))$. On any interval $\{z\}-1/2$ integrates to at most $1/8$ by its primitive $\{z\}(\{z\}-1)/2$. Integrating over horizontal layers bounds each integral by $(U-l)/2$ plus one eighth the maximum density.
This leaves the required surplus of $.001$. All numerical bounds are verified programmatically in rational arithmetic.

\subsection{Approximating the Limiting Ratio}\label{computability}

We now show how to approximate $\beta$ to any prescribed accuracy by linear programming.

\begin{theorem}\label{thm:limitpoly}
For every rational $0<\eps\le1$, we can approximate $\beta$ to additive error $\eps$ in time polynomial in $1/\eps$ and the encoding length of $\eps$.
\end{theorem}

To prove Theorem~\ref{thm:limitpoly}, we discretize~\eqref{value} onto a grid of step size $1/h$. For each trial ratio $r$, a first linear program identifies the feasible rates for each rank list and proposed cost vector, and a second linear program seeks a feasible distribution over the retained lists. Bisection on $r$ together with Lemma~\ref{lem:repair} yields the stated accuracy and running time.

\begin{proof}
We approximate~\eqref{value} by restricting ranks and positive values of $b$ to positive multiples of $1/h$, where $h\ge2000$ is divisible by $20$. Then $B=2.65$ lies on the grid. We require one rank in $(0,1]$ per list, expected multiplicity $1/h$ at each grid point in $(0,B]$ and mean rate one. We denote by $Q_h$ the minimum ratio under these restrictions and first decide whether $Q_h\le r$ for a given rational $r$.

For a fixed grid list $T=(t_1,\ldots,t_k)$ and grid costs $1\ge z_1\ge\cdots\ge z_k\ge0$, we ask whether some step function $b$ induced by a distribution over bins satisfies $b(t_i+)\ge z_i$ for each $i$. For every $z_i>0$, we need the expected number of items of cost at least $z_i$ to exceed $t_i$. We can round each cost down to the largest proposed cost it meets and delete cheaper items. This preserves the required counts. A bin then has at most $h$ items of at most four distinct costs. We maximize a common slack in $[0,1]$ in the count constraints over distributions of these bin configurations. We keep the cost vector exactly when this linear program admits positive slack.

For a retained vector the infimum of $V(b)$ is
$V_z=\sum_{i=1}^k\left(t_i-t_{i-1}\right)\cdot z_i$, where $t_0=0$.
Indeed, every such $b$ has cost at least $z_i$ through $t_i$, giving the lower bound. For the reverse bound, we choose a sufficiently small $\delta>0$, lower the costs to $z_1$ through $t_1+\delta$, then to $z_i$ on $(t_{i-1}+\delta,t_i+\delta]$ for $i\ge2$, and delete all later items. As in Lemma~\ref{records}, this step function is realizable by lowering individual costs. The right limits meet all the bounds even at tied ranks. We obtain volume $V_z+\delta\cdot z_1$.

For every retained vector we impose
$\sum_{i=1}^k z_i+p\cdot\left(1-V_z\right)\le r$.
Necessity follows as $\delta\to0$. For sufficiency, the actual right limits of any such $b$ with costs on the grid serve as the proposed costs. Since $V(b)\ge V_z$, the cost in~\eqref{risk} is at most $r$.

Since $V_z\le1$, the feasible rates in $[0,2]$ form either an empty set or an interval $[0,p_T]$ with rational endpoint. We discard lists with no feasible rate and solve a linear program for weights $\lambda_T\ge0$ summing to one with the prescribed rank multiplicities and $\sum_T\lambda_T\cdot p_T\ge1$. Given feasible weights, we scale the rates down to mean one.

If each rank is rounded up to the next grid point (keeping ranks already on the grid), the required multiplicities are preserved, and the cost can only decrease. Hence $Q_h\le\beta$. Conversely, a grid solution has expected count at least $y-1/h$ through each $y\le B$. If the values of any such step function $b$ are rounded down to the grid, the volume decreases and at most $4/h$ is lost in total at the recorded ranks. By Lemma~\ref{lem:repair} with $\omega=1/h$, we obtain
$Q_h\le\beta\le\max\left\{Q_h+4/h,1.5\right\}+33/h$.
Since $1.5+33/h\le1.5165<\beta$, we have $0\le\beta-Q_h\le37/h$.

We choose $h$ to be the smallest multiple of $20$ at least $\max\{2000,74/\eps\}$.
Then $\beta-Q_h\le\eps/2$.
Bisection on $[0,2]$ approximates $Q_h$ to within $\eps/2$ in $O(\log(2/\eps))$ iterations, using dyadic trial ratios.
There are $O(h^4)$ choices each for the rank list, the cost vector and the bin configuration.
All the linear programs have size and coefficient bit length polynomial in $h$ and the bit length of the trial ratio, which gives the claimed running time and a total error of at most $\eps$.
\end{proof}

\end{document}